\documentclass[11pt,a4paper]{article}
\usepackage[margin=0.85in]{geometry}
\usepackage{amsmath,amssymb}
\usepackage{graphicx}
\usepackage{booktabs}
\usepackage{longtable}
\usepackage{multirow}
\usepackage{array}
\usepackage[table]{xcolor}
\usepackage[super,numbers,sort&compress]{natbib}
\usepackage[colorlinks=true,linkcolor=blue!55!black,citecolor=blue!55!black,urlcolor=blue!55!black]{hyperref}
\usepackage{caption}
\usepackage{setspace}
\usepackage{microtype}
\usepackage{fancyhdr}

\definecolor{gqcbg}{HTML}{FDECEB}
\definecolor{hdrbg}{HTML}{F2F4F7}
\title{\Large\bfseries Human--AI design of a force-supervised 16-parameter reaction density functional}
\author{Longhan Shen\textsuperscript{1,2}, Tong Zhu\textsuperscript{3,4,*}, and Jinzhe Zeng\textsuperscript{1,2,5,6,*}}
\date{\small%
\textsuperscript{1}School of Artificial Intelligence and Data Science, University of Science and Technology of China, Hefei 230026, P.R. China\\
\textsuperscript{2}Suzhou Institute for Advanced Research, University of Science and Technology of China, Suzhou 215123, P.R. China\\
\textsuperscript{3}Shanghai Engineering Research Center of Molecular Therapeutics and New Drug Development, School of Chemistry and Molecular Engineering, East China Normal University, Shanghai 200062, P.R. China\\
\textsuperscript{4}SII-ECNU Joint Autonomous Chemistry Laboratory, Shanghai Innovation Institute, Shanghai 200003, P.R. China\\
\textsuperscript{5}State Key Laboratory of Precision and Intelligent Chemistry, University of Science and Technology of China, Hefei 230026, P.R. China\\
\textsuperscript{6}Suzhou Big Data \& AI Research and Engineering Center, Suzhou 215123, P.R. China\\
\textsuperscript{*}Correspondence: \texttt{tzhu@lps.ecnu.edu.cn}; \texttt{jinzhe.zeng@ustc.edu.cn}}

\begin{document}
\maketitle

\begin{abstract}
In quantum chemistry, machine-learning interatomic potentials and neural exchange--correlation functionals rely on massive parameterizations at the expense of analytical transparency, yet remain vulnerable to barrier outliers, open-shell convergence failures, or gas-phase transition-state ordering inversions. Here we show that a language-model agent, given explicit physical constraints and five brief milestone prompts, drives analytical formulation, failure diagnosis, and parameter compression to yield GQC-Rxn-3c: a self-consistent Kohn--Sham composite functional with 16 continuously fitted exact rational parameters and no neural layers inside the self-consistent field (SCF) cycle. Trained jointly on reaction energies and coupled-cluster reaction-path forces via implicit adjoint differentiation, the model underwent three diagnostic redesign cycles---two reducing free parameters ($20 \to 17 \to 16$)---while force supervision cuts held-out path-force errors by $\sim$40\% relative to matched energy-only refits. Trained on 10 main-group elements and supporting 72 (H--La and Hf--Rn), GQC-Rxn-3c reaches 1.82~kcal~mol$^{-1}$ MAE on held-out BH9 barriers at 5.1--7.5$\times$ single-GPU speedups over triple-zeta $\omega$B97M-V and Skala-1.1 on a 45-atom test molecule, and matches triple-zeta accuracy on zero-metal-training closed-shell organometallic sets (1.54--1.98~kcal~mol$^{-1}$ on MOBH28 and MOR41). Across hundred-atom open-shell Ni(III) catalysts, it achieves 100\% convergence (including in continuum solvent, capturing a dielectric sign reversal inaccessible to vacuum MLIPs) and reproduces composite gas-phase DFT diastereomeric ordering on all 9/9 fixed-geometry pairs. On 160 post-freeze prospective barriers (158 converged), it records 3.47~kcal~mol$^{-1}$ MAE---ahead of r$^2$SCAN-3c yet behind triple-zeta hybrids (within uncertainty of $\omega$B97X-3c and MACE-OMOL-0)---exposing delocalization and polar-bonding limits while showing how constrained human--AI discovery can compress rather than inflate physical theories.
\end{abstract}

\section{Introduction}

Predicting chemical reactivity and catalytic selectivity requires accurate Born--Oppenheimer potential energy surfaces across breaking and forming bonds\cite{Schlegel_WiresComputMolSci_2011_v1_p790,Unsleber_AnnuRevPhysChem_2020_v71_p121,Truhlar_NatComputSci_2026_v6_p222}. As artificial intelligence expands from automating laboratory workflows\cite{Boiko_Nature_2023_v624_p570,MBran_NatMachIntell_2024_v6_p525,Gottweis_arXiv_2025_p2502.18864} to assisting physical model design\cite{RomeraParedes_Nature_2024_v625_p468}, electronic-structure theory confronts a persistent trade-off between parameter scale and physical interpretability. Recent data-driven efforts follow three main routes: machine-learning interatomic potentials (MLIPs) that bypass electronic wavefunctions, such as MACE-OMOL-0\cite{Levine_arXiv_2025_p2505.08762} and AIMNet2-rxn\cite{Anstine_ChemSci_2025_v16_p10228,Anstine_SciAdv_2026_v12_peaea1557}; neural-network exchange--correlation (XC) functionals evaluated on quadrature grids, including DM21\cite{Kirkpatrick_Science_2021_v374_p1385} and Skala-1.1\cite{Luise_arXiv_2026_p2506.14665}; and hybrid analytical--neural architectures that embed exact physical constraints into neural networks\cite{Kalita_AccChemRes_2021_v54_p818,Pokharel_JChemPhys_2022_v157_p174106,Nagai_PhysRevResearch_2022_v4_p013106}, learn post-SCF density corrections (NeuralXC\cite{Dick_NatCommun_2020_v11_p3509}), or restrict shallow networks to local-hybrid mixing functions (LH24n and LH25nP\cite{Wodynski_JChemTheoryComput_2025_v21_p762,Wodynski_JComputChem_2026_v47_pe70294}). Embedding exact limits or analytical strong-correlation terms curbs fractional-spin and thermochemical artifacts compared with unconstrained neural models. Unlike formal mathematical constructions that admit automated deductive verification, however, electronic-structure approximations lack an exact oracle; keeping neural networks inside or atop the Kohn--Sham cycle still introduces extrapolation risk, system-specific residual features, or expensive triple-zeta gradient evaluations.

For mechanistic chemistry, both black-box parameter scaling and conventional energy-only density functional design face complementary limitations. Within their training domain, foundation MLIPs achieve low average errors, yet they develop heavy outlier tails on unfamiliar transition-state bond topologies and can invert gas-phase DFT transition-state ordering on contested open-shell catalysts. Neural-XC functionals preserve a Kohn--Sham orbital backbone, but at their recommended triple-zeta basis they run nearly an order of magnitude slower on a single GPU, exceed 32~GB memory limits on analytic gradients near hundred-atom substrates, and suffer open-shell transition-metal convergence failures. Classical analytical methods face an equally persistent balance between accuracy, smoothness, and cost. Semiempirical tight-binding models (GFN2-xTB\cite{Bannwarth_JChemTheoryComput_2019_v15_p1652} and g-xTB\cite{Froitzheim_ChemRxiv_2025}) lose accuracy during covalent bond cleavage, and pure-functional composites (B97-3c\cite{Brandenburg_JChemPhys_2018_v148_p64104} and r$^2$SCAN-3c\cite{Grimme_JChemPhys_2021_v154_p64103}) systematically underestimate barriers owing to delocalization error. Compact hybrid $\omega$B97X-3c\cite{Muller_JChemPhys_2023_v158_p14103} retains systematic biases on cycloadditions and stretched-bond forces, whereas triple-zeta hybrids (M06-2X-D3(0)/def2-TZVP\cite{Zhao_TheorChemAcc_2008_v120_p215,Grimme_JChemPhys_2010_v132_p154104} and $\omega$B97M-V/def2-TZVPD\cite{Mardirossian_JChemPhys_2016_v144_p214110}) trade off quadrature-grid noise and transition-metal degradation or high computational cost. Extending Medvedev et al.'s demonstration that energy-fitted functionals can degrade electron densities\cite{Medvedev_Science_2017_v355_p49}, empirical density functionals---including kinetic hybrids such as BMK\cite{Boese_JChemPhys_2004_v121_p3405} and modern composite methods---have been fitted for three decades almost exclusively to fixed-geometry energies, leaving XC potential derivatives along reactive paths underconstrained.

A distinct analytical direction uses automated search under explicit physical constraints to construct closed-form expressions rather than neural weights, spanning evolutionary symbolic regression (SyFES/GAS22\cite{Ma_SciAdv_2022_v8_peabq0279}), inverse generalized Kohn--Sham potential reconstruction\cite{Subramanian_arXiv_2026_p2609.15845}, and language-model agent workflows for XC functional design\cite{Duston_arXiv_2026_p2605.05460,Adhikari_arXiv_2026_p2609.19419,Chandrasekhar_arXiv_2026_p2611.13329}. These studies confirm that physical constraints are indispensable to prevent overfitting scalar energy benchmarks. Existing symbolic and agentic workflows, however, optimize isolated $E_{\mathrm{xc}}$ formulas against fixed-geometry energies, band gaps, or static potentials inside large basis sets or pure semilocal rungs, where incremental gains over established triple-zeta hybrids do not offset their runtime cost. They neither supervise self-consistent nuclear forces along reactive paths nor co-design the orbital basis, short-range basis-incompleteness potential, and effective-core-potential (ECP) scaling needed for high-throughput periodic-table reactivity. Bridging symbolic discovery and mechanistic chemistry requires pairing cross-component failure diagnosis and parameter-reducing simplification with coupled-cluster force supervision. It also requires separating the stochastic discovery trace from a deterministic closed-form functional specified by exact rational parameters.

Here we demonstrate constrained human--AI functional design through GQC-Rxn-3c. Given pre-specified physical constraints and five brief milestone prompts, a language-model agent formulated the range-separated hybrid architecture, constructed reaction-family out-of-sample splits and a 1,500-frame coupled-cluster reaction-path force dataset (150 training frames), executed Hessian-whitened implicit adjoint force supervision, diagnosed systematic failures back to their mathematical origins, and compressed the functional across three redesign cycles, two of which reduced free parameters ($20 \to 17 \to 16$). Containing no neural layers inside the SCF cycle, trained on 10 main-group elements, and supporting all 72 standard Karlsruhe def2 elements (H--La and Hf--Rn, excluding $4f$ lanthanides Ce--Lu), GQC-Rxn-3c sits on both the global and self-consistent electronic-structure accuracy--speed Pareto frontiers (Fig.~1). It achieves balanced accuracy across main-group reactivity, path forces, physical observables (electron densities, transition-state Hessians, and heavy-element bonds), and zero-metal-training $3d$--$5d$ transition-metal catalysis, while complete GMTKN55\cite{Goerigk_PhysChemChemPhys_2017_v19_p32184} thermochemistry and post-freeze prospective barriers delineate clear double-zeta BSSE and 10\% short-range-exchange boundaries.

\section{Results}

\subsection{Constrained human--AI discovery reaches the accuracy--speed Pareto frontier}

Developing a composite density functional typically requires extensive manual basis screening, outlier analysis, and trial-and-error tuning. We instead established an agent-driven workflow governed by five pre-Stage-I rules: no neural layers inside SCF, exact rational parameters to eliminate decimal rounding drift across implementations, reaction-family separation between training and out-of-sample sets, separate restricted/unrestricted Kohn--Sham (RKS/UKS) reporting, and no heavy-element or transition-metal training data (Fig.~1a and Table~1; Supplementary Note~2). Starting from an open goal to build a fast reactivity-focused electronic-structure method, the agent analysed delocalization errors and meta-generalized gradient approximation (meta-GGA) grid noise across existing methods. It proposed a range-separated hybrid (RSH) meta-GGA composite ($\omega = 3/10\ \mathrm{bohr}^{-1}$, separating 100\% long-range exact exchange from 10\% short-range exact exchange across a length scale $\omega^{-1} \approx 1.76$~\AA{} between equilibrium and stretched transition-state bonds), truncated at polynomial degree $i+j \le 2$ with the exact short-range exchange uniform-electron-gas (UEG) limit ($c_{x,00} = 1 - c_{x,\mathrm{SR}}$) and supervised jointly on reaction energies and coupled-cluster forces.

Before any fitting began, the agent grouped 2,997 main-group species (2,291 reactions) by bond-change, local transition-state environment, and heavy-atom scaffold signatures. It held out a target 60\% of BH9\cite{Prasad_JChemTheoryComput_2022_v18_p151} reaction families (518 barriers and 259 reaction energies; Methods) together with six GMTKN55 barrier subsets (GMTKN55-6, 167 barriers). In parallel, it generated GQC-Rxn-CC300, a 300-path (1,500-frame) composite DF-CCSD(T)/CBS(D,T) energy-and-force dataset sampled from Transition1x\cite{Schreiner_SciData_2022_v9_p779} using GenerativeQC\cite{Xu_arXiv_2026_p2611.24744} (combining two-point MP2/CBS(D,T) with a cc-pVDZ $\Delta[\mathrm{CCSD(T)}-\mathrm{MP2}]$ correction; Methods).

To benchmark accuracy against cost, we timed single-point energy-plus-force (E+F) evaluations for all six DFT methods inside the identical GPU4PySCF~1.9.3 / PySCF~2.14.0 environment on a 45-atom fluorinated organic molecule ($\mathrm{C_{19}H_{17}N_4F_5}$, BH9 entry 02\_68P, grid level~2) using one NVIDIA GeForce RTX~5090 GPU (Fig.~1b and Supplementary Table~S12). GQC-Rxn-3c reaches 1.82~kcal~mol$^{-1}$ held-out BH9 MAE in 23.21~s (17.49~s SCF, 5.70~s gradient, 0.013~s DFT-D4\cite{Caldeweyher_JChemPhys_2019_v150_p154122} and 1-SRB), placing it on both the global and self-consistent electronic-structure Pareto frontiers. This frozen-v1.3 timing uses a standalone compiled FP64 CUDA/NVRTC XC script in GPU4PySCF\cite{Wu_WiresComputMolSci_2025_v15_pe70008} (the uncompiled public Python/NumPy wrapper runs in 36.3~s and restricts analytic forces to CPU PySCF; Methods), consistent with archived GenerativeQC\cite{Xu_arXiv_2026_p2611.24744} native CUDA runs (21.2--22.4~s; scaling and cross-backend parity details in Methods).

Against competing baselines in the identical GPU4PySCF~1.9.3 environment (throughout, r$^2$SCAN-3c includes its official analytical geometrical counterpoise correction [gCP]\cite{Kruse_JChemPhys_2012_v136_p154101} unless noted otherwise), GQC-Rxn-3c cuts BH9 barrier error 4.2-fold relative to pure meta-GGA r$^2$SCAN-3c (16.6~s, 7.62~kcal~mol$^{-1}$) and lowers error by 30.3\% relative to $\omega$B97X-3c (18.2~s, 2.61~kcal~mol$^{-1}$). Although $\omega$B97X-3c runs $1.27\times$ faster owing to its smaller ECP basis---placing both compact hybrids on the self-consistent electronic-structure frontier---GQC-Rxn-3c remains the sole compact composite on the global frontier, where MACE-OMOL-0 dominates higher-MAE composites. It matches triple-zeta M06-2X-D3(0)/def2-TZVP (1.83~kcal~mol$^{-1}$, 44.5~s) at a 1.9$\times$ speedup, beats neural-XC Skala-1.1/def2-TZVP (2.56~kcal~mol$^{-1}$ across 512/518 converged barriers, 173.7~s at grid~2) by 28.9\% in aggregate error at a 7.5$\times$ speedup, and approaches triple-zeta $\omega$B97M-V/def2-TZVPD (1.55~kcal~mol$^{-1}$, 118.7~s) at a 5.1$\times$ speedup under its default VV10\cite{Vydrov_JChemPhys_2010_v133_p244103} nonlocal grid (Table~3). Across seven core reactivity and catalysis metrics spanning six benchmarks---BH9 MAE and RMSE, GMTKN55-6 barriers, CC300 path forces, CYCLO70\cite{Alfonso-Ramos_JChemTheoryComput_2025_v21_p8907} cycloaddition barriers, and zero-metal-training closed-shell $3d$--$5d$ transition-metal sets MOBH28\cite{Iron_JPhysChemA_2019_v123_p3761} and MOR41\cite{Dohm_JChemTheoryComput_2018_v14_p2596}---GQC-Rxn-3c maintains consistent accuracy without single-metric overfitting (Fig.~1c and Table~3; open-shell organometallic, general thermochemical, and prospective boundaries are evaluated below). It lowers error by 1.05--4.90$\times$ in 26 of 28 point-estimate comparisons against r$^2$SCAN-3c, $\omega$B97X-3c, M06-2X-D3(0), and MACE-OMOL-0, matching M06-2X-D3(0) within 0.01~kcal~mol$^{-1}$ on the remaining two. Against the much slower triple-zeta references, it outperforms Skala-1.1 on BH9 barriers, error tails, and MOR41, improves upon $\omega$B97M-V on CC300 forces, and ties $\omega$B97M-V within bootstrap uncertainty on both MOBH28 and MOR41, while trailing 7.5$\times$ slower Skala-1.1 on GMTKN55-6 and CC300 forces and 5.1$\times$ slower $\omega$B97M-V on main-group barriers (Supplementary Table~S11c).

\begin{figure}[htbp]
\centering
\includegraphics[width=\textwidth]{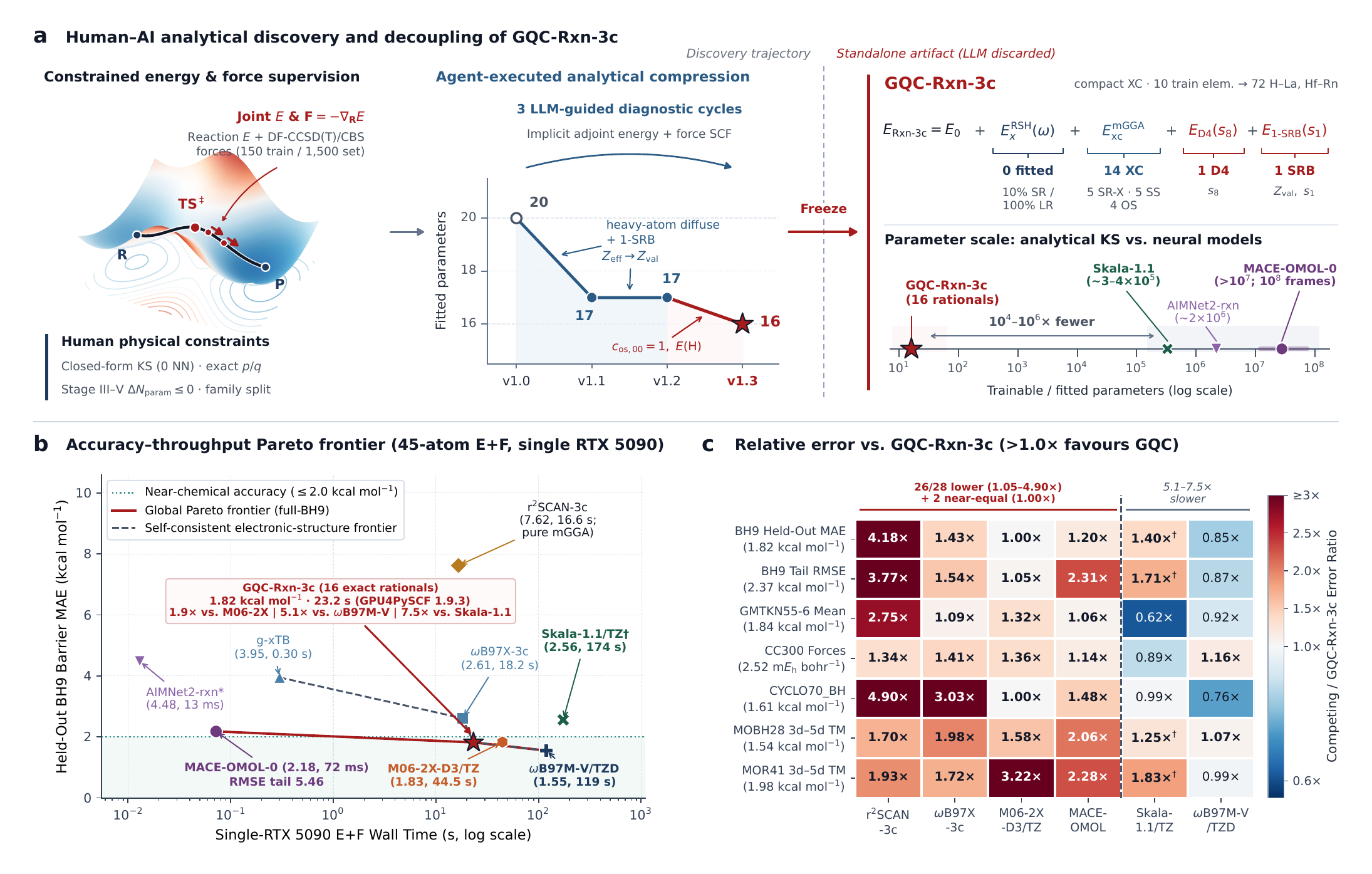}
\caption*{\textbf{Fig. 1 | Human--AI design of GQC-Rxn-3c and cross-method benchmark performance.} \textbf{a}, Constrained discovery workflow separating the search trace from the frozen analytical functional. Joint reaction-energy and DF-CCSD(T)/CBS force supervision (150 training frames from 30 five-frame paths in the 1,500-frame CC300 set) drives three diagnostic cycles ($\Delta N_{\mathrm{param}} \le 0$ from Stage~III onward) that compress the model from 20 to 16 continuously fitted exact rational parameters (v1.0 $\to$ v1.3), trained on 10 main-group elements and transferred across 72 def2 elements (H--La and Hf--Rn), where $E_0 = E_{\mathrm{nuc}} + \mathrm{Tr}(D h) + \frac{1}{2}\mathrm{Tr}(D J[D])$ and ``0 fitted'' denotes continuously fitted parameters (discrete $\omega$ and $c_{x,\mathrm{SR}}$ are grid-screened and locked as exact rationals). \textbf{b}, Single RTX~5090 energy-plus-force (E+F) wall time on the 45-atom BH9 test molecule (grid~2) versus held-out BH9 barrier MAE ($n = 518$, grid~3), showing global (red, full-BH9 methods) and self-consistent electronic-structure (grey dashed) Pareto frontiers. Frozen-v1.3 GQC-Rxn-3c with compiled CUDA/NVRTC XC is marked by a star (23.2~s; all six DFT methods timed inside the same GPU4PySCF~1.9.3 environment); Skala-1.1/TZ$^\dagger$ covers 512/518 converged BH9 barriers, AIMNet2-rxn* reflects its neutral C/H/N/O accuracy subset and 45-atom latency proxy (excluded from the full-BH9 global frontier), and $\omega$B97M-V uses its default nonlocal correlation grid. \textbf{c}, Full-precision relative error ratios across seven reactivity and transition-metal benchmarks ($>1.0\times$ favours GQC-Rxn-3c; r$^2$SCAN-3c includes gCP; CC300 uses uniform frame-averaged MAE). Daggers ($\dagger$) mark converged Skala-1.1/def2-TZVP subsets: paired MOBH28 (46/56, $1.25\times$), paired MOR41 (35/41, $1.83\times$), and aggregate BH9 (512/518).}
\end{figure}

\begin{table}[htbp]
\centering
\caption*{\textbf{Table 1 | Key theoretical transitions and milestone prompts during the discovery of GQC-Rxn-3c (energies in kcal~mol$^{-1}$; bond lengths in pm).}}
\scriptsize
\renewcommand{\arraystretch}{1.18}
\setlength{\tabcolsep}{5pt}
\resizebox{\textwidth}{!}{%
\begin{tabular}{>{\raggedright\arraybackslash}p{2.3cm}>{\raggedright\arraybackslash}p{4.1cm}>{\raggedright\arraybackslash}p{5.5cm}>{\raggedright\arraybackslash}p{3.9cm}}
\toprule
Discovery Stage & Milestone Prompt / Question & Agent-Executed Formulation, Diagnosis \& Redesign & Direct Outcome \\
\midrule
\textbf{Stage I}\newline Open framing \& architecture & Open goal: develop a reactivity-focused electronic-structure method under pre-specified constraints, leaving the technical route to the agent. & Analysed bond-cleavage self-interaction error and meta-GGA grid noise; proposed a neural-free, bounded $i+j \le 2$ force-supervised RSH composite and reaction-family splits. & Analytical functional architecture and frozen train/val/out-of-sample split. \\
\addlinespace[4pt]
\textbf{Stage II}\newline Benchmarks \& dispersion check & Verify CBS reference reliability; add $\omega$B97X-3c comparison; evaluate whether S66 error warrants gCP\cite{Kruse_JChemPhys_2012_v136_p154101} (decision left to agent). & Built 1,500-frame DF-CCSD(T)/CBS path-force set; analysed dispersion--BSSE coupling; introduced Cholesky Hessian-whitened implicit adjoint optimization. & Linearized surrogate $\kappa$: $10^6 \to 1$; matched 2,997-species multi-method baseline. \\
\addlinespace[4pt]
\textbf{Stage III}\newline v1.0 $\to$ v1.1 physical redesign & 11-element scope, absent transition metals, and 3.11~pm third-row bond contraction; evaluate whether a single unified functional is preferable. & Traced BH76-RKS barrier errors (6.70, 16 anionic $\mathrm{S_N2}$ + 4 neutral) to missing heavy-atom diffuse shells and Cl--Cl contraction to $22.7\times$ charge-prefactor ($17.2\times$ radial force) divergence relative to C--C in $(Z_A Z_B)^{3/2}$ SRB; formulated ma-def2-svp-pol + linear 1-SRB + zero-force anchors. & Parameters $20 \to 17$; BH76-RKS $6.70 \to 0.90$; W4-17 all-bond $1.12 \to 0.83$~pm (3rd-row $3.11 \to 2.36$); 72-element def2 scope enabled. \\
\addlinespace[4pt]
\textbf{Stage IV}\newline Periodic-table check \& v1.1 $\to$ v1.2 $Z_{\mathrm{val}}$ closure & Add MLIP/neural-XC comparisons, density/heavy-element checks, and resolve the heavy-atom 1-SRB artifact. & Evaluated 55/55 GMTKN55, Dip146/Pol130, $3d$--$5d$ transition metals, Ni(III), and HMGB11; traced Period~3--6 contractions and ROST61 reaction~16 to unscreened core/semi-core charge and the ECP jump in $Z_{\mathrm{eff}}$; replaced $Z_{\mathrm{eff}} \to Z_{\mathrm{val}}$ analytically via C--C equivalence ($s_1 = 1377/151454$, zero refit). & HMGB11 $22.59 \to 2.17$~pm ($10.4\times$); HEAVYSB11 $13.46 \to 3.16$; MOR41 $6.07 \to 3.42$; ROST61 $6.61 \to 5.37$; W4-17 all-bond $0.83 \to 0.72$~pm. \\
\addlinespace[4pt]
\textbf{Stage V}\newline v1.2 $\to$ v1.3 opp.-spin UEG \& H-norm compression & Identify any simple physical refinement that improves accuracy further without adding parameters. & Diagnosed the linear $\Delta N_e$ offset in ionization/electron-affinity (IP/EA) sets DIPCS10 (63.52), G21IP (32.67), and G21EA (30.00) from $E(\mathrm{H}) = -0.557\ E_\mathrm{h}$ ($-36.4$ error) and unconstrained correlation UEG limits; fixed $c_{\mathrm{os},00} = 1$ and added a neutral H-atom energy penalty inside adjoint refinement with zero IP/EA training data. & Parameters $17 \to 16$; DIPCS10 $63.52 \to 5.27$ ($12.1\times$), G21EA $30.00 \to 3.07$ ($9.8\times$), G21IP $32.67 \to 3.86$ ($8.5\times$); GMTKN55 $7.17 \to 6.49$ (51 non-overlap $7.79 \to 6.89$); MOBH28 $2.08 \to 1.54$, MOR41 $3.42 \to 1.98$, ROST61 $5.37 \to 4.44$, L7 $1.35 \to 0.80$, W4-17 $0.72 \to 0.65$~pm. \\
\bottomrule
\end{tabular}%
}
\end{table}

\subsection{Physical root-cause diagnosis compresses the functional from 20 to 16 parameters}

Tracing systematic errors to their mathematical origin and revising the functional form accordingly mirrors classical density-functional design, such as the analytical regularization of SCAN\cite{Sun_PhysRevLett_2015_v115_p036402} into r$^2$SCAN\cite{Furness_JPhysChemLett_2020_v11_p8208}. To prevent an automated diagnostic loop from overfitting benchmark feedback, we enforce three explicit constraint tiers: (i) the five pre-Stage-I governance rules above, (ii) Stage-I \emph{a priori} architectural limits fixed before fitting ($i+j \le 2$, 100\% long-range exact exchange, and $c_{x,00} = 1 - c_{x,\mathrm{SR}}$), and (iii) diagnostic constraints introduced after observing Stages~III--V failure modes. This diagnostic tier enforces non-increasing parameter count ($\Delta N_{\mathrm{param}} \le 0$) without element-specific lookup tables, valence-count 1-SRB scaling ($Z_{\mathrm{val}}$), and the opposite-spin UEG limit ($c_{\mathrm{os},00}=1$) paired with a neutral H-atom energy penalty. Redesign terminated once the three internal mathematical artifacts were resolved and remaining errors reflected double-zeta single-reference Kohn--Sham boundaries.

Within each candidate form, our two-step optimizer screens linear parameters by fixed-density bounded Ridge regression across a discrete grid of four physical hyperparameters ($\omega, c_{x,\mathrm{SR}}, a_1, a_2$, locked to simple rationals alongside fixed $\eta = 9/2$ and inherited B97M coordinate scales; Methods), then refines the remaining continuous rational parameters on reaction energies and coupled-cluster forces jointly via directional-envelope implicit adjoint differentiation\cite{Kasim_PhysRevLett_2021_v127_p126403}. Exploiting Schwarz symmetry for $\mathbf{F} = -\nabla_{\mathbf{R}} E^*$ along unit force-sensitivity direction $\hat{\mathbf{v}} = \mathbf{v}/\|\mathbf{v}\|$ ($\mathbf{v} = \partial\mathcal{L}_F/\partial\mathbf{F}$), $\partial_{\boldsymbol{\theta}}(\mathbf{v}\cdot\mathbf{F}) = -\|\mathbf{v}\|\,(\hat{\mathbf{v}}\cdot\nabla_{\mathbf{R}})[\partial_{\boldsymbol{\theta}} E|_{\mathbf{D}^*}]$, two-point displaced SCF solves capture coupled-perturbed Kohn--Sham (CPKS) orbital, Pulay, and moving-grid responses in $O(1)$ SCF evaluations without unrolling SCF cycles. Cholesky whitening reduces the condition number of the linearized fixed-density Gauss--Newton surrogate Hessian from $\kappa \approx 10^6$ to $\sim 1$. The resulting 20-parameter prototype, v1.0, paired def2-SVP with a four-scale variant (4-SRB) of the B97-3c $(Z_A Z_B)^{3/2}$ short-range basis correction\cite{Brandenburg_JChemPhys_2018_v148_p64104}.

Three distinct physical failures across Stages~III--V drove three diagnostic redesigns with two parameter-compression steps ($20 \to 17 \to 17 \to 16$; Fig.~2, Table~2, and Supplementary Table~S2). First, v1.0 suffered 6.70~kcal~mol$^{-1}$ MAE on closed-shell BH76-RKS barriers (16 anionic $\mathrm{S_N2}$ and 4 neutral reactions), 3.11~pm third-row bond contraction on W4-17\cite{Karton_JComputChem_2017_v38_p2063} validation molecules, and an 11-element scope. Because excess negative charge in anionic transition states resides on electronegative heavy atoms while bonded hydrogen $1s$ orbitals remain compact, the agent built ma-def2-svp-pol: combining compact $2p$-polarized def2-SVP\cite{Weigend_PhysChemChemPhys_2005_v7_p3297} on H with minimally augmented ma-def2-SV(P)\cite{Zheng_TheorChemAcc_2011_v128_p295} on $Z \ge 2$ and Karlsruhe def2-ECPs ($Z \ge 37$, enabling 72-element coverage alongside def2-universal-jkfit\cite{Weigend_JComputChem_2008_v29_p167}). This modest 16--24\% basis increase cut BH76-RKS error by 87\% ($6.70 \to 0.90$~kcal~mol$^{-1}$) and S66x8\cite{Rezac_JChemTheoryComput_2011_v7_p2427} validation error by 29\% ($0.66 \to 0.47$~kcal~mol$^{-1}$). Simultaneously, differentiating $(Z_A Z_B)^{3/2}$ exposed a 22.7-fold charge-prefactor jump relative to C--C ($17.2\times$ stronger attractive force, 32.7~$\mathrm{m}E_\mathrm{h}\,\mathrm{bohr}^{-1}$ at Cl--Cl; Fig.~2b), while collinearity checks showed the four $\eta_k$ exponents were redundant. Lowering the charge exponent to $(Z_{\mathrm{eff},A} Z_{\mathrm{eff},B})^{1.0}$, collapsing 4-SRB into single-scale 1-SRB ($\eta = 9/2$, one parameter $s_1$), and adding W4-17 training zero-force anchors cut three free parameters ($20 \to 17$, v1.1).

Second, periodic-table testing of v1.1 uncovered severe heavy-bond contractions in HMGB11\cite{Grimme_JChemPhys_2015_v143_p054107} (22.59~pm MAD) and a $+44.17$~kcal~mol$^{-1}$ error on open-shell dissociation ROST61\cite{Maurer_JChemTheoryComput_2021_v17_p6134} reaction~16. Both traced to a single physical flaw: short-range double-zeta covalent basis-set incompleteness error (BSIE) is a valence-shell overlap effect, yet $Z_{\mathrm{eff}} = Z - n_{\mathrm{ecp}}$ counts tightly bound core and semi-core electrons in all-electron Period~3--4 atoms (28 Ar+$3d$ core electrons in Br) before jumping non-monotonically across the $Z = 37$ ECP boundary ($\mathrm{Cl}: 17 \to \mathrm{Br}: 35 \to \mathrm{I}: 25$). That unscreened core charge generated an 86.1~$\mathrm{m}E_\mathrm{h}\,\mathrm{bohr}^{-1}$ radial pull at $\mathrm{Br_2}$ reduced distance 1.00 (Fig.~2b) and inflated $Z_{\mathrm{eff}}(\mathrm{V})Z_{\mathrm{eff}}(\mathrm{Br})$ to 805. With zero refitting, the agent replaced $Z_{\mathrm{eff}}$ with bounded periodic-group valence counts $Z_{\mathrm{val}}$ (resetting from 12 to 3 across the $d \to p$ block boundary; Supplementary Table~S1b) and mapped $s_1$ analytically via exact C--C pair invariance:
\begin{equation*}
s_1^{\mathrm{v1.2}} = \frac{Z_{\mathrm{eff}}(\mathrm{C})^2}{Z_{\mathrm{val}}(\mathrm{C})^2}\,s_1^{\mathrm{v1.1}} = \frac{6^2}{4^2}\cdot\frac{306}{75727} = \frac{1377}{151454}.
\end{equation*}
Because 1-SRB decays super-exponentially with distance, this closed-form rescaling leaves noncovalent S66x8 energies unchanged (0.47~kcal~mol$^{-1}$) and preserves organic barriers (BH9 validation MAE 1.46~kcal~mol$^{-1}$). Stripping the 10 Ne-core electrons from Period~3 elements simultaneously tightened W4-17 third-row bonds ($2.36 \to 1.65$~pm), BH76-RKS barriers ($0.90 \to 0.74$~kcal~mol$^{-1}$), HMGB11 ($22.59 \to 2.17$~pm), and MOR41 ($6.07 \to 3.42$~kcal~mol$^{-1}$; Stage~IV, v1.2).

Third, auditing complete GMTKN55 on v1.2 revealed errors growing linearly with electron-number change $|\Delta N_e|$ on ionization and electron-affinity (IP/EA) subsets: $\sim$30--33~kcal~mol$^{-1}$ on G21EA and G21IP ($|\Delta N_e|=1$) and 63.52~kcal~mol$^{-1}$ on DIPCS10 ($|\Delta N_e|=2$). Because every training reaction conserved electron count ($\Delta N_e = 0$) while both correlation UEG coefficients were unconstrained, total energies carried a $\sim -31$~kcal~mol$^{-1}$ per-electron drift, placing $E(\mathrm{H})$ 36.40~kcal~mol$^{-1}$ below basis-matched $E_{\mathrm{UHF}}(\mathrm{H})$. A simple post-hoc shift $E' = E_{\mathrm{v1.2}} + a N_e$ would already cut pooled 71-reaction IP/EA RMSE from 38.16 to 5.67~kcal~mol$^{-1}$ (Supplementary Note~1), but would leave electron-conserving chemistry unchanged. Instead, the agent fixed the opposite-spin UEG limit $c_{\mathrm{os},00} = 1$ ($17 \to 16$ parameters, leaving $c_{\mathrm{ss},00} = 57/839$ free) and added a neutral H-atom energy penalty inside the adjoint refit with zero empirical IP/EA data. This joint Stage~V refit cut H-atom error 200-fold to $-0.184$~kcal~mol$^{-1}$ and pooled IP/EA RMSE to 4.81~kcal~mol$^{-1}$, while simultaneously improving W4-17 all-bond MAD ($0.72 \to 0.65$~pm, with third-row bonds relaxing modestly from $1.65 \to 1.86$~pm) and MOR41/MOBH28 transition-metal benchmarks (Table~2). Across additional non-fitted benchmarks, it also improved electron densities, CYCLO70, L7, and ROST61 (Tables~1 and~3; Supplementary Note~3 and Tables~S3--S6 and~S10), trading $\sim$0.10~kcal~mol$^{-1}$ on held-out BH9 barriers ($1.729 \to 1.825$) and $+9.7\%$ ($+0.22\ \mathrm{m}E_\mathrm{h}\,\mathrm{bohr}^{-1}$) on CC300 path forces.

Energy decomposition of the spin-polarized H atom clarifies both the mechanism and exact scope of Stage~V's constraints. Because $E_{c,\mathrm{os}} = 0$ identically for one electron, fixing $c_{\mathrm{os},00} = 1$ introduces no one-electron self-correlation conflict, whereas locking $c_{\mathrm{ss},00} = 1$ under $i+j \le 2$ truncation and 10\% short-range exact exchange would add negative same-spin correlation that compounds rather than offsets the H-atom exchange--Coulomb residual. Leaving $c_{\mathrm{ss},00} = 57/839$ unconstrained means that only the opposite-spin component---not the total correlation functional---satisfies the exact UEG limit, and same-spin correlation reaches $g_{\mathrm{ss}}(1,0) = -10.95$ (with $c_{\mathrm{ss},20} = -5.96$ against the $-6$ optimization bound) while $g_{\mathrm{os}} \in [-0.29, 7.66]$ across the von Weizs\"acker domain (Supplementary Note~1). The $-0.184$~kcal~mol$^{-1}$ H-atom residual therefore reflects empirical cancellation between exchange--Coulomb ($J + E_x = -16.85$~kcal~mol$^{-1}$), positive same-spin correlation ($E_{c,\mathrm{ss}} = +16.61$~kcal~mol$^{-1}$), and a $+0.06$~kcal~mol$^{-1}$ one-electron kinetic/nuclear relaxation difference relative to UHF. With short-range exact exchange held at 10\%, the H-atom anchor removes per-electron gauge drift without eliminating fractional-charge delocalization ($-14.95$~kcal~mol$^{-1}$ on $\mathrm{H}^{0.5+}$) or high-$Z$ one-electron self-interaction error ($\mathrm{He}^+$: $-26.4$; $\mathrm{Li}^{2+}$: $-51.7$~kcal~mol$^{-1}$ versus UHF; Supplementary Note~1).

Across the full v1.0 $\to$ v1.3 trajectory (Table~2), expanding element scope, adding diffuse heavy-atom shells, and rebalancing force supervision from 545 CC300 frames ($w_F = 2.5 \times 10^6$ in v1.0) to 150 CC300 plus 136 W4-17 equilibrium frames ($w_F = 6 \times 10^5$ in v1.3) lowered BH9 barrier MAE by 13.6\% ($2.11 \to 1.82$) and CC300 path-energy MAE by 34.0\% ($3.54 \to 2.33$~kcal~mol$^{-1}$). Frame-averaged force MAE rose concurrently from 1.72 to 2.52~$\mathrm{m}E_\mathrm{h}\,\mathrm{bohr}^{-1}$---a cross-version energy--force--scope trade-off distinct from the fixed-architecture causal gain of force supervision. With all three internal artifacts resolved, iteration terminated and all 16 rational parameters were frozen.

To isolate the causal effect of nuclear force supervision inside this frozen 16-parameter architecture, we ran a matched-hyperparameter $2 \times 2$ factorial ablation across identical non-force settings (noting unequal L-BFGS-B evaluation counts between energy-only runs and early-stopped force runs; Supplementary Table~S2b). Removing both force channels (Model~A, $w_F = 0$) lets $s_1$ drift $+52\%$ upward and DFT-D4 $s_8$ inflate 2.37-fold as compensating scalar-energy sinks. Adding force supervision (Model~D, v1.3) cuts held-out CC300 force MAE by 40.4\% atom-pooled ($4.14 \to 2.47\ \mathrm{m}E_\mathrm{h}\,\mathrm{bohr}^{-1}$; 39.9\% frame-averaged), reduces W4-17 X--H bond errors 4.4-fold ($0.64 \to 0.14$~pm; all-bond MAD $0.83 \to 0.65$~pm), lowers 10-TS real-mode Hessian errors by 17.2\% ($38.25 \to 31.66$~cm$^{-1}$), and more than halves worst imaginary-mode grid jitter ($16.62 \to 7.72$~cm$^{-1}$ across 12 transition states), while improving BH9-RKS ($1.74 \to 1.67$), BH9 reaction energies, reaction-weighted GMTKN55-6 ($1.82 \to 1.80$), and CC300 path energies. These gains come with near-neutral energy trade-offs on overall BH9 MAE ($1.78 \to 1.82$~kcal~mol$^{-1}$; UKS $1.81 \to 2.00$) and unweighted GMTKN55-6 ($1.81 \to 1.84$), alongside modest increases on non-X--H heavy bonds ($+5.6\%$; third-row $+23.5\%$) and imaginary-mode MAE ($+9.3\%$). A box-locked energy-only control using Model~D's exact Cholesky transform confirms a 39.6\% atom-pooled (39.1\% frame-averaged) path-force reduction independent of whitened bounds (Methods).

Separating the two force channels in Models~B and~C clarifies their complementary roles and illustrates the multi-objective trade-off that motivates combining both channels in Model~D. Equal per-frame averaging across 150 CC300 and 136 W4-17 frames lowers CC300's effective weight by 47.6\% from Model~B to Model~D, trading some reactive-force sharpness for equilibrium anchoring. CC300 path forces alone (Model~B) yield the lowest reactive-force errors (2.12~$\mathrm{m}E_\mathrm{h}\,\mathrm{bohr}^{-1}$ frame-averaged) and Hessian grid jitter, but undersupervise equilibrium geometries (0.20~pm X--H and 1.99~pm third-row bond MADs), widen BH9 RMSE tails (2.46~kcal~mol$^{-1}$), and degrade GMTKN55-6 barriers (1.94 unweighted). W4-17 zero-force anchors alone (Model~C) tighten equilibrium bonds and BH9 tails, yet soften reactive forces (2.96) and collapse DFT-D4 $s_8$ to zero. Combining both channels in Model~D locks $s_1$ at their midpoint, preserves dispersion ($s_8 = 0.2815$), and tightens X--H/third-row bonds (0.14 / 1.86~pm) alongside BH9 and GMTKN55-6 barriers. It also keeps the short-range exchange factor bounded within $g_x(w, u) \in [0.881, 4.280]$ across the von Weizs\"acker physically allowed domain (Fig.~2c), providing a balanced compromise across barriers, forces, geometries, and vibrational smoothness rather than optimizing any single metric in isolation.

\begin{figure}[htbp]
\centering
\includegraphics[width=\textwidth]{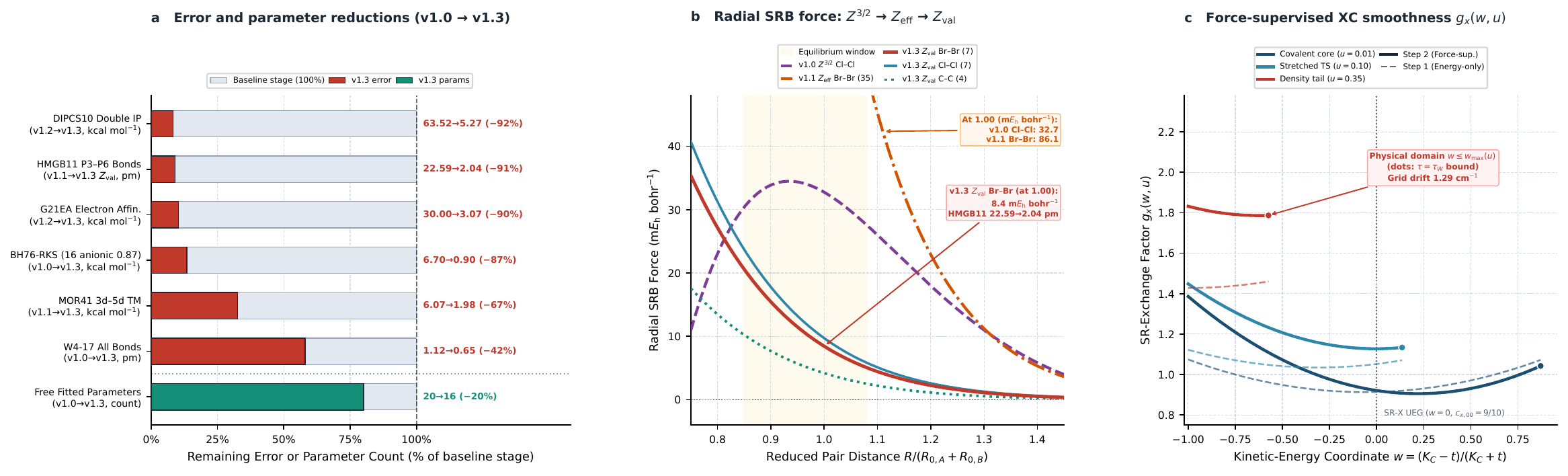}
\caption*{\textbf{Fig. 2 | Physical mechanisms of failure diagnosis and parameter-reducing redesign (v1.0 $\to$ v1.3).} \textbf{a}, Relative reductions in parameter count ($20 \to 16$, teal) and benchmark errors normalized to prior stages (100\%) across DIPCS10 ($-92\%$), HMGB11 ($-91\%$), G21EA ($-90\%$), BH76-RKS ($-87\%$), MOR41 ($-67\%$), and W4-17 all-bond MAD ($-42\%$). \textbf{b}, Radial SRB force profiles contrasting v1.0 $(Z_A Z_B)^{3/2}$ Cl--Cl divergence (32.7~$\mathrm{m}E_\mathrm{h}\,\mathrm{bohr}^{-1}$ at $R_{AB}/(R_{0,A}+R_{0,B})=1.00$), the v1.1 $Z_{\mathrm{eff}}$ Br--Br spike (86.1~$\mathrm{m}E_\mathrm{h}\,\mathrm{bohr}^{-1}$), and the bounded v1.3 $Z_{\mathrm{val}}$ curves (8.4~$\mathrm{m}E_\mathrm{h}\,\mathrm{bohr}^{-1}$ for Br--Br at reduced distance 1.00). \textbf{c}, Bounded $i+j \le 2$ short-range exchange enhancement factor $g_x(w,u)$ within the von Weizs\"acker physically allowed domain ($w \le w_{\max}(u)$, $\tau \ge \tau_W$; filled endpoints) before (dashed, Step~1) and after (solid, v1.3) force-supervised adjoint refinement, yielding 4.7$\times$ lower Hessian grid jitter than M06-2X-D3(0)/def2-TZVP (1.29 versus 6.08~cm$^{-1}$).}
\end{figure}

\begin{table}[htbp]
\centering
\caption*{\textbf{Table 2 | Evolution of functional architecture and validation/out-of-sample metrics across redesign stages (energies in kcal~mol$^{-1}$; CC300 frame-averaged force MAE in $\mathrm{m}E_\mathrm{h}\,\mathrm{bohr}^{-1}$; bond-length MADs in pm; --- indicates not evaluated or outside element scope).}\textsuperscript{a}}
\scriptsize
\renewcommand{\arraystretch}{1.22}
\setlength{\tabcolsep}{3.0pt}
\resizebox{\textwidth}{!}{%
\begin{tabular}{lllcccccccc}
\toprule
Stage & \shortstack[l]{Orbital Basis, SRB\\\& Physical Norms} & Scope & Params & \shortstack{BH9\\Val / Out} & \shortstack{BH9\\RE} & \shortstack{CC300\\Force MAE} & \shortstack{BH76-\\RKS} & \shortstack{DIPCS10 /\\G21IP / G21EA} & \shortstack{W4-17 /\\HMGB11} & \shortstack{MOR41 /\\MOBH28} \\
\midrule
v1.0 Step 1 & def2-SVP + 4-SRB $(Z_A Z_B)^{3/2}$ & 11 elem. & 20 & 1.77 / --- & --- & --- & --- & --- / --- / --- & --- / --- & --- / --- \\
v1.0 Frozen & def2-SVP + 4-SRB (adjoint) & 11 elem. & 20 & 1.80 / 2.11 & 2.68 & 1.72 & 6.70 & --- / --- / --- & 1.12 / --- & --- / --- \\
v1.1 Frozen & ma-def2-svp-pol + 1-SRB ($Z_{\mathrm{eff}}^{1.0}$) & 72 elem. & 17 & 1.46 / 1.74 & 2.07 & 2.30 & 0.90 & 63.52 / 32.67 / 30.00 & 0.83 / 22.59 & 6.07 / 2.13 \\
v1.2 Frozen & ma-def2-svp-pol + 1-SRB ($Z_{\mathrm{val}}^{1.0}$) & 72 elem. & 17 & 1.46 / 1.73 & 2.04 & 2.30 & 0.74 & 63.52 / 32.67 / 30.00 & 0.72 / 2.17 & 3.42 / 2.08 \\
\rowcolor{gqcbg} \textbf{v1.3 Frozen} & \textbf{ma-def2-svp-pol + $Z_{\mathrm{val}}$ + $c_{\mathrm{os},00}=1$, H-norm} & \textbf{72 elem.} & \textbf{16} & \textbf{1.61 / 1.82} & \textbf{2.11} & \textbf{2.52} & \textbf{0.90} & \textbf{5.27 / 3.86 / 3.07} & \textbf{0.65 / 2.04} & \textbf{1.98 / 1.54} \\
\bottomrule
\end{tabular}%
}
\vspace{3pt}\begin{minipage}{\textwidth}\scriptsize \textsuperscript{a} All four frozen versions use identical held-out locks (BH9 518 barriers / 259 reaction energies; CC300 415 frames). v1.0 Frozen uses the balanced adjoint checkpoint (BH9 validation MAE 1.804, 545 force frames at $w_F = 2.5 \times 10^6$, CC300 path $\Delta E$ MAE 3.54~kcal~mol$^{-1}$, force RMSE 3.20~$\mathrm{m}E_\mathrm{h}\,\mathrm{bohr}^{-1}$); v1.1--v1.3 use 150 CC300 + 136 W4-17 zero-force frames at $w_F = 6 \times 10^5$ (CC300 path $\Delta E$ MAE 2.23, 2.26, and 2.33~kcal~mol$^{-1}$; force RMSE 3.74, 3.79, and 3.94~$\mathrm{m}E_\mathrm{h}\,\mathrm{bohr}^{-1}$; Supplementary Table~S2).\end{minipage}
\end{table}

\subsection{Closed-form transferability suppresses main-group barrier error tails}

Across the frozen held-out main-group suite (944 reactions, 1,273 species spanning BH9 and GMTKN55-6) and external organic benchmarks CYCLO70\cite{Alfonso-Ramos_JChemTheoryComput_2025_v21_p8907} and L7\cite{Sedlak_JChemTheoryComput_2013_v9_p3364} (Table~3 and Fig.~3; three-tier benchmark provenance detailed in Methods), GQC-Rxn-3c converges 100\% of all 1,273 species (1,020 in BH9). On held-out BH9 barriers ($n = 518$), it attains 1.82~kcal~mol$^{-1}$ MAE and 2.37~kcal~mol$^{-1}$ RMSE, lowering closed-shell RKS barrier error by 49.6\% relative to $\omega$B97X-3c (1.67 versus 3.31~kcal~mol$^{-1}$, while trailing by 0.20~kcal~mol$^{-1}$ on open-shell BH9-UKS at 2.00 versus 1.80) and reaching 2.11~kcal~mol$^{-1}$ on BH9 reaction energies. Rigid-body 3D alignment audits confirm that shared reactants do not inflate BH9 accuracy, yielding 1.76--1.84~kcal~mol$^{-1}$ after excluding regioisomeric or shared-reactant paths (Methods). On GMTKN55-6, GQC-Rxn-3c reaches 1.84~kcal~mol$^{-1}$ unweighted mean MAE (1.80 reaction-weighted across 167 barriers; 1.85~kcal~mol$^{-1}$ across the five strictly non-diagnostic subsets excluding BH76), ahead of M06-2X-D3(0), $\omega$B97X-3c, MACE-OMOL-0, and r$^2$SCAN-3c, with 1.12~kcal~mol$^{-1}$ on BHPERI and 0.90~kcal~mol$^{-1}$ on BH76-RKS (where diffuse heavy-atom shells aid anionic transition states relative to non-augmented def2-TZVP baselines).

Comparing against neural potentials and neural-XC functionals shows why error tails matter beyond mean accuracy (additional tight-binding and AIMNet2 baselines in Supplementary Table~S11). AIMNet2-rxn reaches 4.48~kcal~mol$^{-1}$ MAE on its neutral C/H/N/O BH9 subset and 10.95~kcal~mol$^{-1}$ on L7. MACE-OMOL-0 achieves competitive mean errors on BH9 (2.18) and GMTKN55-6 (1.96), yet develops heavy outlier tails on unfamiliar transition states: BH9 RMSE climbs to 5.46~kcal~mol$^{-1}$ and CYCLO70 maximum error reaches 8.30~kcal~mol$^{-1}$ on the matched $\le 57$-atom set (15.10~kcal~mol$^{-1}$ across all 140 barriers). Neural-XC Skala-1.1/def2-TZVP excels on small closed-shell GMTKN55-6 barriers (1.14) and CYCLO70 (1.60), but degrades to 2.56 MAE and 4.04 RMSE on BH9 (with three UKS convergence failures), runs 7.5$\times$ slower, and exceeds 32~GB of GPU memory for 95-atom analytic forces. GQC-Rxn-3c, however, attains 1.61~kcal~mol$^{-1}$ MAE (max 5.62) on matched CYCLO70 ($n = 130$), matching M06-2X-D3(0) in aggregate MAE (1.62) and Skala-1.1 within bootstrap uncertainty while outperforming $\omega$B97X-3c (4.88) and r$^2$SCAN-3c (7.90; both $p < 10^{-4}$). On the up-to-112-atom L7 dispersion complexes, GQC-Rxn-3c reaches 0.80~kcal~mol$^{-1}$ MAE (max 2.33, 21/21 converged), statistically indistinguishable from triple-zeta $\omega$B97M-V/def2-TZVPD (0.83; Supplementary Table~S11c).

\begin{figure}[htbp]
\centering
\includegraphics[width=\textwidth]{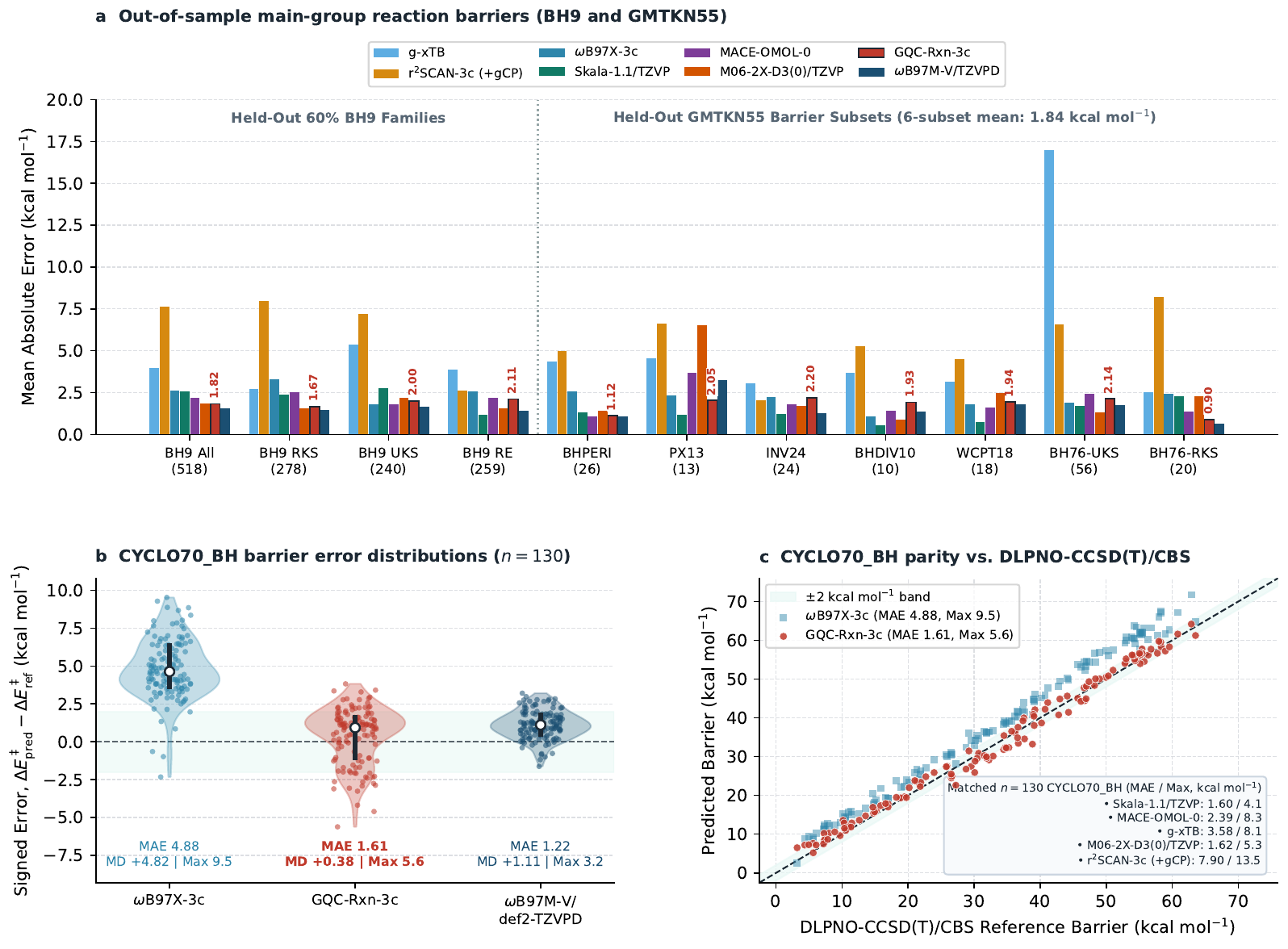}
\caption*{\textbf{Fig. 3 | Out-of-sample main-group reaction barriers and external organic benchmarks.} \textbf{a}, Held-out BH9 metrics (all 518 barriers, 278 RKS, 240 UKS, and 259 reaction energies [RE]; Skala-1.1/def2-TZVP covers 512/518 converged barriers) and the six held-out GMTKN55-6 barrier subsets (five non-diagnostic external subsets plus diagnostic-informed holdout BH76 split into 20 RKS and 56 UKS barriers; official r$^2$SCAN-3c includes gCP across all subsets). \textbf{b}, Signed CYCLO70 cycloaddition barrier error distributions ($n = 130$). \textbf{c}, Parity plot of CYCLO70 predicted versus domain-based local pair natural orbital (DLPNO)-CCSD(T)/CBS barriers alongside summary errors for competing methods.}
\end{figure}

\begin{table}[htbp]
\centering
\caption*{\textbf{Table 3 | Cross-method benchmark summary comparing GQC-Rxn-3c (shaded) with eight representative electronic-structure and machine-learning methods (energies in kcal~mol$^{-1}$; bold indicates best primary value per metric/subset at each column's stated level of theory, excluding quadruple-zeta literature entries marked $\ddagger$ and unsupported-element proxies marked *; --- = not evaluated; N/A = unsupported domain/observable).}}
\scriptsize
\renewcommand{\arraystretch}{1.20}
\setlength{\tabcolsep}{3.4pt}
\resizebox{\textwidth}{!}{%
\begin{tabular}{lcccccccc>{\columncolor{gqcbg}}c}
\toprule
Benchmark (Count; Metric) & g-xTB & \shortstack{r$^2$SCAN\\-3c\textsuperscript{b}} & \shortstack{$\omega$B97X\\-3c} & \shortstack{M06-2X-D3\\/TZVP} & \shortstack{$\omega$B97M-V\\/TZVPD} & \shortstack{AIMNet2\\-rxn\textsuperscript{d}} & \shortstack{MACE-\\OMOL-0} & \shortstack{Skala-1.1\\/TZVP} & \textbf{\shortstack{GQC-\\Rxn-3c}} \\
\midrule
BH9 Held-Out Barriers (518; MAE / RMSE)\textsuperscript{a} & 3.95 / 5.94 & 7.62 / 8.92 & 2.61 / 3.63 & 1.83 / 2.49 & \textbf{1.55} / 2.07 & 4.48 / 5.68* & 2.18 / 5.46 & 2.56 / 4.04$^\dagger$ & 1.82 / 2.37 \\
GMTKN55-6 Barriers (167; Mean MAE)\textsuperscript{a} & 5.32 & 5.06 & 2.01 & 2.44 & 1.70 & 4.26* & 1.96 & \textbf{1.14} & 1.84 \\
\quad BH76-RKS (20; 16 anionic, MAE) & 2.53 & 8.22 & 2.42 & 2.30 & \textbf{0.64} & N/A & 1.36 & 2.28 & 0.90 \\
CYCLO70 Barriers (130; MAE / max)\textsuperscript{a} & 3.58 / 8.1 & 7.90 / 13.5 & 4.88 / 9.5 & 1.62 / 5.3 & \textbf{1.22} / 3.2 & 4.20 / 15.0* & 2.39 / 8.3 & 1.60 / 4.1 & 1.61 / 5.6 \\
L7 Dispersion (7; MAE / max) & 3.49 / 8.8 & 1.71 / 3.8 & 2.04 / 5.2 & 1.74 / 3.9 & 0.83 / 2.0 & 10.95 / 42.1 & 1.32 / 2.8 & 1.34 / 2.9 & \textbf{0.80} / 2.3 \\
\addlinespace[2pt]
CC300 Forces (415; FA MAE / RMSE)\textsuperscript{a} & 3.98 / 6.29 & 3.37 / 4.61 & 3.55 / 5.37 & 3.42 / 5.37 & 2.92 / 4.64 & 3.19 / 5.23*$^{\mathrm{ap}}$ & 2.88 / 4.31 & \textbf{2.23} / 3.43 & 2.52 / 3.94 \\
Dip146 Dipole (145; MAE in D / RRE) & --- & 0.110 / 7.42\% & 0.167 / 10.78\% & 0.100 / 6.45\% & \textbf{0.073} / 5.02\% & N/A & N/A & --- & 0.129 / 8.75\% \\
Pol130 Polariz.\ (130; MAE / RMSE in \AA$^3$) & --- & 0.919 / 2.883 & 1.303 / 3.690 & 0.884 / 2.352$^\dagger$ & \textbf{0.311} / 1.199$^\dagger$ & N/A & N/A & --- & 0.753 / 1.456$^\dagger$ \\
W4-17 Bonds (211; All / 2nd-row in pm) & 0.93 / 1.29 & 1.02 / 0.79 & 0.68 / 1.05$^\dagger$ & 0.62 / 1.04$^\dagger$ & 0.50 / 0.81 & N/A & 0.55 / 0.80 & \textbf{0.44} / 0.69$^\dagger$ & 0.65 / \textbf{0.60} \\
HMGB11 Period 3--6 Bonds (11; MAD in pm) & --- & \textbf{1.6}$^\S$ & \textbf{1.6}$^\S$ & --- & --- & N/A & --- & --- & 2.04 \\
\addlinespace[2pt]
GMTKN55 55/55 WTMAD-2 (All / Bar.)\textsuperscript{c} & 12.01 / 20.70\textsuperscript{c} & 7.50$^\S$ / 15.34\textsuperscript{b} & 5.24 / 5.13\textsuperscript{c} & 5.99 / 4.54 & \textbf{3.39} / \textbf{3.45} & N/A & 53.42 / 4.45\textsuperscript{c} & 2.80 / 3.46$^\ddagger$ & 6.49 / 4.32 \\
MOBH28 TM Barriers (56; MAE / max) & 3.81 / 14.5 & 2.62 / 9.0 & 3.05 / 9.1 & 2.43 / 10.8 & 1.65 / 6.1 & N/A & 3.19 / 14.7 & 1.94 / 9.1$^\dagger$ & \textbf{1.54} / 4.8 \\
MOR41 Closed-Shell TM (41; MAE / max) & 6.74 / 18.6 & 3.83 / 12.5 & 3.39 / 10.9 & 6.36 / 19.1 & \textbf{1.95} / 4.8 & N/A & 4.51 / 18.3 & 3.18 / 8.3$^\dagger$ & 1.98 / 5.1 \\
ROST61 Open-Shell TM (61; MAE / max) & 7.12 / 25.0 & \textbf{2.99} / 10.8 & 5.64 / 27.5 & 7.08 / 38.6 & 2.78 / ---$^\ddagger$ & N/A & 4.83 / 23.0 & 3.38 / ---$^\ddagger$ & 4.44 / 39.3 \\
Prospective GSCDB137 (Non-TRIP50 60 / Matched 158)\textsuperscript{e} & --- & 5.30 / 4.97 & 3.74 / 2.68 & 3.22 / 2.81 & \textbf{2.26} / \textbf{2.60} & N/A & 3.19 / 2.83 & --- & 3.45 / 3.47 \\
\addlinespace[2pt]
RTX 5090 E+F Time (45-atom, grid 2, s)\textsuperscript{f} & 0.30 & 16.59 & 18.23 & 44.46 & 118.71\textsuperscript{f} & 0.013* & \textbf{0.072} & 173.75 & 23.21\textsuperscript{f} \\
\bottomrule
\end{tabular}%
}
\vspace{3pt}\begin{minipage}{\textwidth}\scriptsize \textsuperscript{a} CC300 reports uniform frame-averaged (FA) MAE / RMSE ($\mathrm{m}E_\mathrm{h}\,\mathrm{bohr}^{-1}$; atom-pooled values in Supplementary Table~S11b; AIMNet2-rxn*$^{\mathrm{ap}}$ shows atom-pooled values). BH9 sensitivity subsets (498 and 374 barriers) are in Methods and Supplementary Note~2; GMTKN55-6 is the unweighted six-subset mean MAE (167 barriers; 5-subset non-diagnostic mean excluding BH76 is 1.85~kcal~mol$^{-1}$); CYCLO70 uses the matched $\le 57$-atom subset ($n = 130$). \textsuperscript{b} Official r$^2$SCAN-3c includes analytical gCP across every barrier, force, organic, geometry (W4-17), and transition-metal row in this table (as well as 12-TS Hessians in Supplementary Table~S7a) except the in-house GPU4PySCF GMTKN55 7-barrier WTMAD-2 (15.34, without gCP), which is paired here with published 55-set r$^2$SCAN-3c+gCP overall WTMAD-2 (7.50$^\S$\cite{Grimme_JChemPhys_2021_v154_p64103}; in-house 55-set without gCP gives 8.82; Supplementary Table~S8a). \textsuperscript{c} GMTKN55 WTMAD-2 uses the 56.84 weight (53/51/47-subset exclusion audits and matched 40-subset $\omega$B97X-3c comparison, 7.08 vs.\ 5.73, in Supplementary Table~S8a); partial-coverage GMTKN55 entries marked \textsuperscript{c} cover 40 complete + 10 partial subsets (1,329 reactions) for $\omega$B97X-3c and 54/55 subsets for g-xTB and MACE-OMOL-0 (MACE-OMOL-0's 53.42 WTMAD-2 is driven by extreme outliers on DIPCS10, DC13, G21IP, SIE4x4, and RG18; Supplementary Table~S8b). \textsuperscript{d} Neutral closed-shell C/H/N/O subsets supported by AIMNet2-rxn (marked *; 0.013~s on the 45-atom fluorinated BH9 molecule is an inference-latency proxy). \textsuperscript{e} Prospective GSCDB137 reports both the 60 non-TRIP50 barriers (TMB11 + ORBH35 + CRBH14, separating the three smaller suites from TRIP50-BH, which accounts for 62\% of barriers and exhibits shared \texttt{minao} triplet traps) and strictly matched 158/160 converged barriers across all four suites (full 160-barrier baseline MAEs in Supplementary Table~S10b). \textsuperscript{f} Strictly same-version single RTX~5090 E+F times on the 45-atom BH9 test molecule (grid~2, GPU4PySCF~1.9.3 / PySCF~2.14.0 across all six DFT methods): v1.3 compiled CUDA/NVRTC XC (23.21~s; repeat 23.20~s; Python/NumPy XC 36.31~s; GenerativeQC native CUDA v1.1 reference 21.22/22.39~s); $\omega$B97M-V uses default VV10 grid level~1, and Skala-1.1/def2-TZVP takes 173.75~s at grid~2 (181.40~s at default grid~3; Supplementary Table~S12). \textit{Table-wide symbols:} $\dagger$ denotes incomplete convergence subsets (Skala-1.1/def2-TZVP: BH9 512/518, W4-17 56/58, MOBH28 46/56, MOR41 35/41; $\omega$B97X-3c and M06-2X-D3: W4-17 57/58; Pol130: 129/130 fully converged molecules [295/296 components] for M06-2X-D3, $\omega$B97M-V, and GQC-Rxn-3c); $\S$ denotes same-level published composite literature values (r$^2$SCAN-3c/$\omega$B97X-3c HMGB11 and r$^2$SCAN-3c+gCP GMTKN55\cite{Grimme_JChemPhys_2021_v154_p64103,Muller_JChemPhys_2023_v158_p14103}); $\ddagger$ denotes higher-basis quadruple-zeta literature values excluded from triple-zeta bolding (Skala-1.1/def2-QZVP GMTKN55 and ROST59 [59/61 reactions]\cite{Luise_arXiv_2026_p2506.14665}, $\omega$B97M-V/def2-QZVPP ROST61\cite{Maurer_JChemTheoryComput_2021_v17_p6134}).\end{minipage}
\end{table}

\subsection{Coupled-cluster force supervision anchors reaction paths, densities, and geometries}

Locating transition states and integrating reaction trajectories demand accurate nuclear forces, smooth second derivatives, and faithful electron densities. Across all 415 held-out nudged elastic band (NEB) frames (83 unseen Transition1x paths) in GQC-Rxn-CC300 referenced to DF-CCSD(T)/CBS(D,T) analytic forces (Fig.~4 and Supplementary Table~S11b), GQC-Rxn-3c converges 100\% of frames with a uniform frame-averaged MAE of 2.52 and RMSE of 3.94~$\mathrm{m}E_\mathrm{h}\,\mathrm{bohr}^{-1}$ (2.47 and 3.85 under atom-component pooling across 14,280 components). Under 83-path clustered paired bootstrap, it significantly outperforms every classical DFT, tight-binding, and MLIP baseline with per-path data ($p < 10^{-4}$): cutting frame-averaged MAE by 25--29\% versus r$^2$SCAN-3c (3.37), M06-2X-D3(0) (3.42), and $\omega$B97X-3c (3.55), and by 12.5\% versus MACE-OMOL-0 (2.88). It also lowers aggregate MAE by 13.8\% below $\omega$B97M-V/def2-TZVPD (2.92, aggregate comparison only) while trailing 7.5$\times$ slower Skala-1.1/def2-TZVP (2.23). Clustering the 83 paths into 19 connected reaction-family/scaffold groups confirms that this advantage is not driven by the two largest groups: excluding both (2.61 versus 2.95--3.79) or weighting all 19 groups equally (2.60 versus 2.94--3.76) preserves the full margin over MACE-OMOL-0 and classical DFT (Supplementary Table~S11b).

Because Transition1x samples intermediate NEB sweeps rather than relaxed stationary points, CC300 probes off-equilibrium reaction-path energetics alongside nuclear forces (full NEB geometry and topology audit in Methods and Supplementary Note~2). Across the 166 resulting fixed-geometry path-energy differences, GQC-Rxn-3c attains 2.33~kcal~mol$^{-1}$ MAE, ahead of $\omega$B97M-V (2.58), M06-2X-D3(0) (2.62), r$^2$SCAN-3c (4.52), and $\omega$B97X-3c (4.55), while trailing MACE-OMOL-0 (2.12) and Skala-1.1/def2-TZVP (1.26). On the TS stage specifically, GQC-Rxn-3c matches MACE-OMOL-0 within bootstrap uncertainty in both frame-averaged MAE (3.16 versus 3.22~$\mathrm{m}E_\mathrm{h}\,\mathrm{bohr}^{-1}$) and RMSE (6.00 versus 5.08, $p = 0.25$). That RMSE difference comes from two high-gradient closed-shell diradicaloid TS geometries (\texttt{sid4428} and \texttt{sid9531}) with strong multireference character that account for 59.8\% of GQC-Rxn-3c's frame-averaged TS MSE and yield 23--33~$\mathrm{m}E_\mathrm{h}\,\mathrm{bohr}^{-1}$ errors across every tested Kohn--Sham functional; allowing broken-symmetry UKS substantially lowers both errors, demonstrating sensitivity to electronic-state choice (Methods and Supplementary Table~S11b).

To evaluate electron-density fidelity alongside force accuracy\cite{Medvedev_Science_2017_v355_p49}, we benchmarked Dip146\cite{Hait_JChemTheoryComput_2018_v14_p1969} (145 molecules) and Pol130\cite{Hait_PhysChemChemPhys_2018_v20_p19800} (130 molecules) from GSCDB137\cite{Liang_JChemTheoryComput_2025_v21_p12601} (Supplementary Tables~S3--S4). Stage~V improved both observables over v1.2: Dip146 reaches 0.129~D MAE (100\% convergence, 23.1\% below $\omega$B97X-3c at 0.167~D, $p = 0.0045$), and Pol130 reaches 0.753~\AA$^3$ MAE (129/130 fully converged molecules [295/296 components], cutting MAE by 42.2\% and RMSE by 60.5\% relative to $\omega$B97X-3c, $p < 10^{-4}$). By avoiding severe polarizability outliers such as $\mathrm{H_2O\text{--}Li}$ and $\mathrm{Mg_2}$, GQC-Rxn-3c keeps aggregate Pol130 MAE and RMSE comparable to triple-zeta r$^2$SCAN-3c (def2-mTZVPP, 0.919) and M06-2X-D3(0) (0.884; cluster-bootstrap differences non-significant), while Dip146 errors, Pol130 relative errors (MARE), and per-molecule rank comparisons remain in favour of the larger triple-zeta bases as expected (Methods and Supplementary Table~S11c).

Truncating the meta-GGA at $i+j \le 2$ keeps second derivatives smooth (Supplementary Tables~S7a--S7b). Across 10 transition states with CCSD(T)/def2-TZVP reference Hessians (part of a 12-TS smoothness and saddle-optimization set; Methods), GQC-Rxn-3c reaches 85.7~cm$^{-1}$ imaginary-frequency MAE---31.0\% below r$^2$SCAN-3c (124.2~cm$^{-1}$), though trailing $\omega$B97X-3c (36.4) and triple-zeta hybrids (56--58~cm$^{-1}$). It achieves 10/10 exact saddle-index agreement with CCSD(T) (versus 9/10 for $\omega$B97X-3c and M06-2X-D3(0)) and 31.7~cm$^{-1}$ MAE across 76 real modes. Across all 12 transition states (135 modes), grid~2 versus grid~4 frequency drift averages 1.29~cm$^{-1}$, cutting meta-GGA quadrature noise 4.7$\times$ relative to M06-2X-D3(0)/def2-TZVP (6.08~cm$^{-1}$). Under full-coordinate geomeTRIC\cite{Wang_JChemPhys_2016_v144_p214108} optimization, all nine nonlinear systems (9/9) converge to exact first-order saddles ($n_{\mathrm{imag}} = 1$; median RMSD 0.0099~\AA, mean $|\Delta E_{\mathrm{relax}}| = 0.11$~kcal~mol$^{-1}$). Among the three linear $D_{\infty h}$ triatomic inversion transition states from INV24, $\mathrm{SO_2}$ converges strictly linearly as a second-order saddle ($n_{\mathrm{imag}} = 2$, matching CCSD(T)), whereas $\mathrm{H_2O}$ and $\mathrm{H_2S}$ are rejected by internal-coordinate linear-angle orthogonalization.

On equilibrium structures (Supplementary Tables~S5--S6), GQC-Rxn-3c converges 58/58 W4-17 validation molecules with 0.65~pm all-bond MAD (ahead of $\omega$B97X-3c at 0.68 and r$^2$SCAN-3c at 1.02~pm), achieving the lowest second-row organic bond error (0.60~pm) and lowest median all-atom RMSD (0.00474~\AA) of any tested method including Skala-1.1 and $\omega$B97M-V (with 0.14~pm on X--H bonds, 1.86~pm on third-row bonds, and 0.34$^\circ$ on angles). On Period~3--6 heavy single bonds in HMGB11 (11/11 converged up to $\mathrm{Pb_2Me_6}$), MAD reaches 2.04~pm (11.1$\times$ tighter than v1.1 at 22.59~pm; max 3.50~pm on Pb--Pb), approaching published r$^2$SCAN-3c and $\omega$B97X-3c (1.6~pm) with zero heavy-element training data.

\begin{figure}[htbp]
\centering
\includegraphics[width=\textwidth]{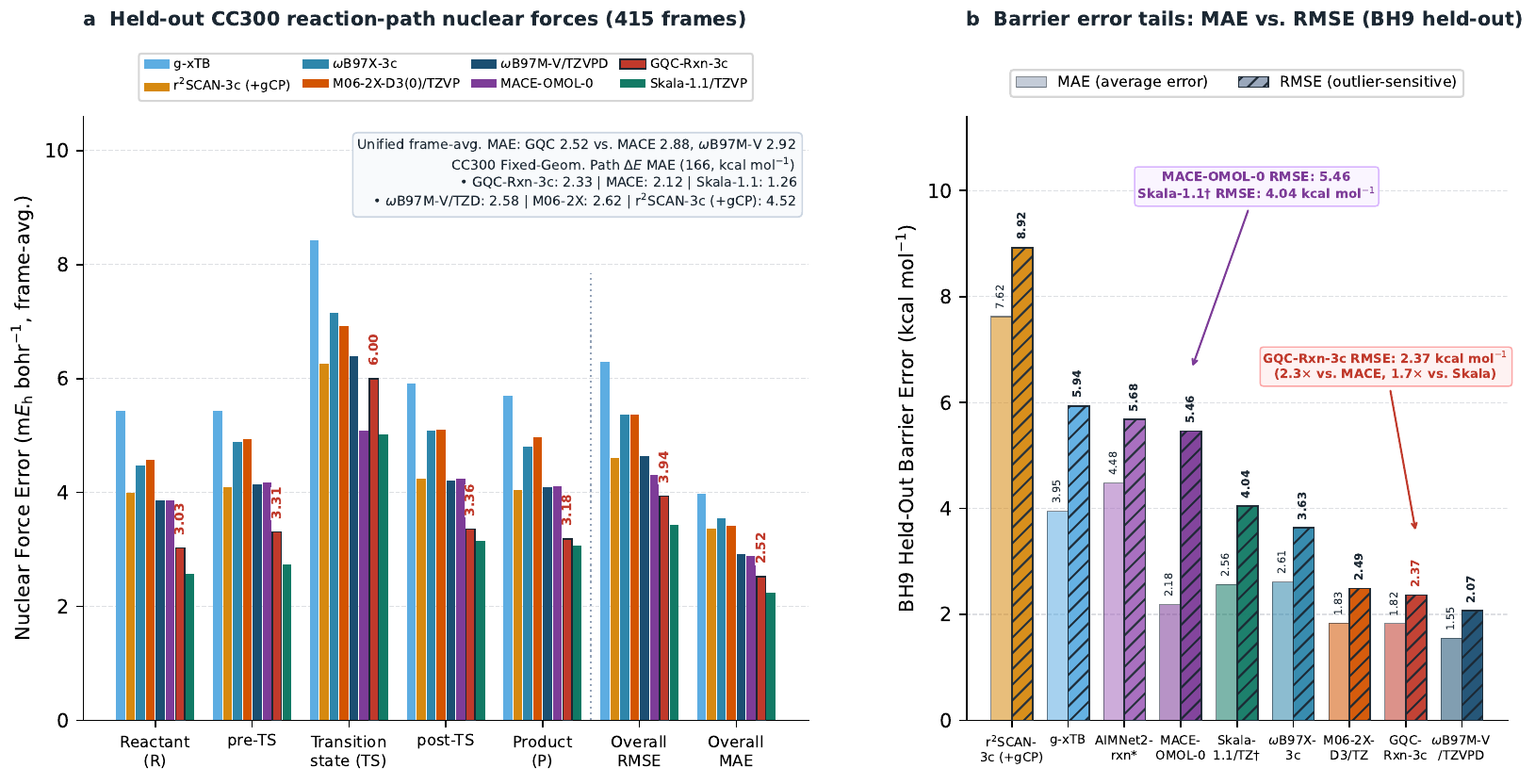}
\caption*{\textbf{Fig. 4 | Coupled-cluster reaction-path nuclear forces and barrier error tails.} \textbf{a}, Uniformly frame-averaged force RMSE across all five nudged elastic band (NEB) reaction-path roles (reactant R, pre-TS, transition state TS, post-TS, product P) alongside overall RMSE and MAE on 415 held-out GQC-Rxn-CC300 frames relative to DF-CCSD(T)/CBS(D,T) (r$^2$SCAN-3c includes official gCP; inset summarizes fixed-geometry path-energy MAEs across the $n = 166$ path energy differences). \textbf{b}, Held-out BH9 barrier MAE versus tail-sensitive RMSE ($n = 518$; Skala-1.1/TZ$^\dagger$ covers 512/518 converged barriers; AIMNet2-rxn* denotes its supported neutral closed-shell C/H/N/O subset), comparing GQC-Rxn-3c against competing DFT, tight-binding, and neural methods.}
\end{figure}

\subsection{Periodic-table thermochemistry and prospective reaction barriers}

Extrapolating without heavy-element or transition-metal training data to elements and properties absent from fitting provides a stringent test of physical transferability. Pairing Karlsruhe def2 basis sets and ECPs with DFT-D4 and valence-count 1-SRB covers all 72 non-lanthanide elements (H--La and Hf--Rn, verified in PySCF\cite{Sun_JChemPhys_2020_v153_p24109}). Across the complete 55-subset GMTKN55 database (1,505 reactions, 2,442/2,442 converged; Fig.~5 and Supplementary Tables~S8a--S8b), GQC-Rxn-3c reaches a weighted total mean absolute deviation-2 (WTMAD-2) of 6.49~kcal~mol$^{-1}$ under the standard 56.84 weight, 1.0~kcal~mol$^{-1}$ below published r$^2$SCAN-3c (7.50) and well ahead of g-xTB (12.01) and MACE-OMOL-0 (53.42, dominated by extreme outliers on charged and noncovalent subsets; Supplementary Table~S8b). Subset-exclusion audits yield 6.25 across 53 subsets excluding RSE43/SIE4x4, 6.89 across 51 strictly non-overlapping subsets (also excluding W4-11/S66), and 7.28 across 47 non-overlapping, non-diagnostic subsets (further excluding diagnostic BH76, DIPCS10, G21IP, and G21EA; versus 7.02 in v1.2, confirming that Stage~V's GMTKN55 gain concentrates in electron-count-changing thermochemistry). Heavy-element sets reach 1.44~kcal~mol$^{-1}$ on HEAVYSB11 (9.3$\times$ tighter than v1.1), 0.50 on HEAVY28, and 0.44 on HAL59.

On the strictly matched cohort of 40 complete subsets shared with $\omega$B97X-3c ($N = 1,076$ identical reactions), each composite shows distinct strengths (Fig.~5). GQC-Rxn-3c achieves lower MAE on 20 of 40 subsets and wins 5 of 7 barrier subsets (barrier WTMAD-2 4.32 versus 5.13 under the 56.84 weight), alongside strong gains on BH76RC, G21EA, AHB21, DARC, and WATER27. BH76 and BHPERI account for 98.4\% of this net barrier advantage, with the remaining five barrier subsets nearly tied at 3.68 versus 3.70. Across overall 40-set general thermochemistry, GQC-Rxn-3c trails $\omega$B97X-3c (7.08 versus 5.73), reflecting double-zeta BSSE without gCP and noncovalent residuals (PCONF21, S22, BSR36), while full 55-set evaluation additionally reflects 10\% short-range exact-exchange delocalization (SIE4x4, 14.10).

To test strictly post-freeze prospective generalization after v1.3 was locked on 11 December 2026, we evaluated four zero-overlap GSCDB137 barrier suites totalling 160 barriers (Supplementary Table~S10b): $4d$/$5d$ transition-metal catalysis (TMB11), oxygen-radical barriers (ORBH35), heterocyclic cycloreversions (CRBH14), and triplet organic barriers (TRIP50-BH\cite{Hughes_JChemTheoryComput_2026_v22_p3530}). Across the 158 commonly converged barriers (one failed GQC-Rxn-3c UKS transition state on TRIP50-BH reaction~13 excludes two barriers), GQC-Rxn-3c records 3.47~kcal~mol$^{-1}$ overall MAE, ranking fifth of six tested methods. It significantly beats r$^2$SCAN-3c (4.97), sits within bootstrap uncertainty of $\omega$B97X-3c (2.68) and MACE-OMOL-0 (2.83), and trails M06-2X-D3(0) (2.81) and $\omega$B97M-V/def2-TZVPD (2.60; TS-clustered resampling gives identical significance across all five baselines).

Breaking down the prospective suite separates domain strengths from delocalization limits (Supplementary Table~S10b). On $4d$/$5d$ transition-metal barriers (TMB11, $n = 11$), GQC-Rxn-3c attains 1.33~kcal~mol$^{-1}$ MAE with the lowest RMSE (1.71) and maximum error (4.13) of all six methods, matching $\omega$B97M-V (1.27) and lowering point-estimate errors relative to $\omega$B97X-3c (2.60) and MACE-OMOL-0 (3.41), with statistical power limited by the small sample size (Methods). On open-shell ORBH35 ($n = 35$), GQC-Rxn-3c achieves 3.19~kcal~mol$^{-1}$ MAE and the lowest RMSE (5.27). Conversely, on concerted heterocyclic cycloreversions (CRBH14, $n = 14$), 10\% short-range exact exchange underestimates all 14 barriers (MAE 5.76, MD $-5.76$, contributing 47.9\% of the $+0.87$~kcal~mol$^{-1}$ overall gap versus $\omega$B97M-V; ahead of r$^2$SCAN-3c at 8.98 but behind $\omega$B97X-3c and $\omega$B97M-V). Combining TMB11, ORBH35, and CRBH14 into the 60-barrier non-TRIP50 subset yields 3.45~kcal~mol$^{-1}$ MAE, well below r$^2$SCAN-3c (5.30) and comparable to MACE-OMOL-0 (3.19) and M06-2X-D3(0) (3.22).

On triplet TRIP50-BH (98 converged barriers), GQC-Rxn-3c records 3.49~kcal~mol$^{-1}$ MAE (median 1.93, matching MACE-OMOL-0 and improving on r$^2$SCAN-3c at median 3.74 and matched MAE 4.77 [4.99 across all 100]). Seven reactions previously flagged as prone to initial-guess-dependent triplet state-selection errors\cite{Hughes_JChemTheoryComput_2026_v22_p3530} account for 81.0\% of GQC-Rxn-3c's TRIP50 squared error (84--91\% for M06-2X-D3(0) and $\omega$B97M-V). Direct post-hoc closed-shell-promoted and orbital-swap UKS searches across all 23 species in those seven reactions confirm excited-triplet \texttt{minao} trapping on six species, lowered by 11.5--36.5~kcal~mol$^{-1}$ to spin-clean ($\langle S^2\rangle = 2.02$) ground triplets (Methods and Supplementary Table~S10b). Resolving those six traps slashes their 14-barrier MAE from 11.40 to 3.33~kcal~mol$^{-1}$ and lowers GQC-Rxn-3c's post-hoc TRIP50-BH MAE to 2.33~kcal~mol$^{-1}$ (RMSE $6.28 \to 3.16$; 158-barrier prospective suite $3.47 \to 2.76$). Because parallel M06-2X-D3(0)/def2-TZVP checks uncover the identical \texttt{minao} traps ($-11.7$ to $-21.1$~kcal~mol$^{-1}$ on four checked reactants) and symmetric post-hoc re-evaluation would similarly lower both triple-zeta hybrids, official prospective rankings remain locked to the uniform default \texttt{minao} protocol.

By contrast, a $+8.93$~kcal~mol$^{-1}$ reaction-energy bias across five triplet acylsilane Brook rearrangements (\texttt{TRIP50\_31}--\texttt{35}, breaking Si--C to form polar Si--O) shows zero state trapping ($0.00$~kcal~mol$^{-1}$ across multi-guess searches on \texttt{TRIP50\_31}). Basis-set tests trace nearly all of the $+2.69$~kcal~mol$^{-1}$ forward-barrier error to double-zeta basis incompleteness ($0.74$~kcal~mol$^{-1}$ in def2-TZVP), whereas the $-6.24$~kcal~mol$^{-1}$ reverse-barrier and $+7.49$~kcal~mol$^{-1}$ triple-zeta reaction-energy residuals reflect intrinsic XC+D4 underbinding of polar Si--O products (Supplementary Table~S10b). These ten Brook-rearrangement barriers contribute 18.4\% of the $+0.87$~kcal~mol$^{-1}$ default-protocol gap versus $\omega$B97M-V; combined with CRBH14 (47.9\%), just 24 barriers (15.2\% of the 158-barrier suite) account for 66.3\% of the total gap (complete additive decomposition in Methods).

\begin{figure}[htbp]
\centering
\includegraphics[width=\textwidth]{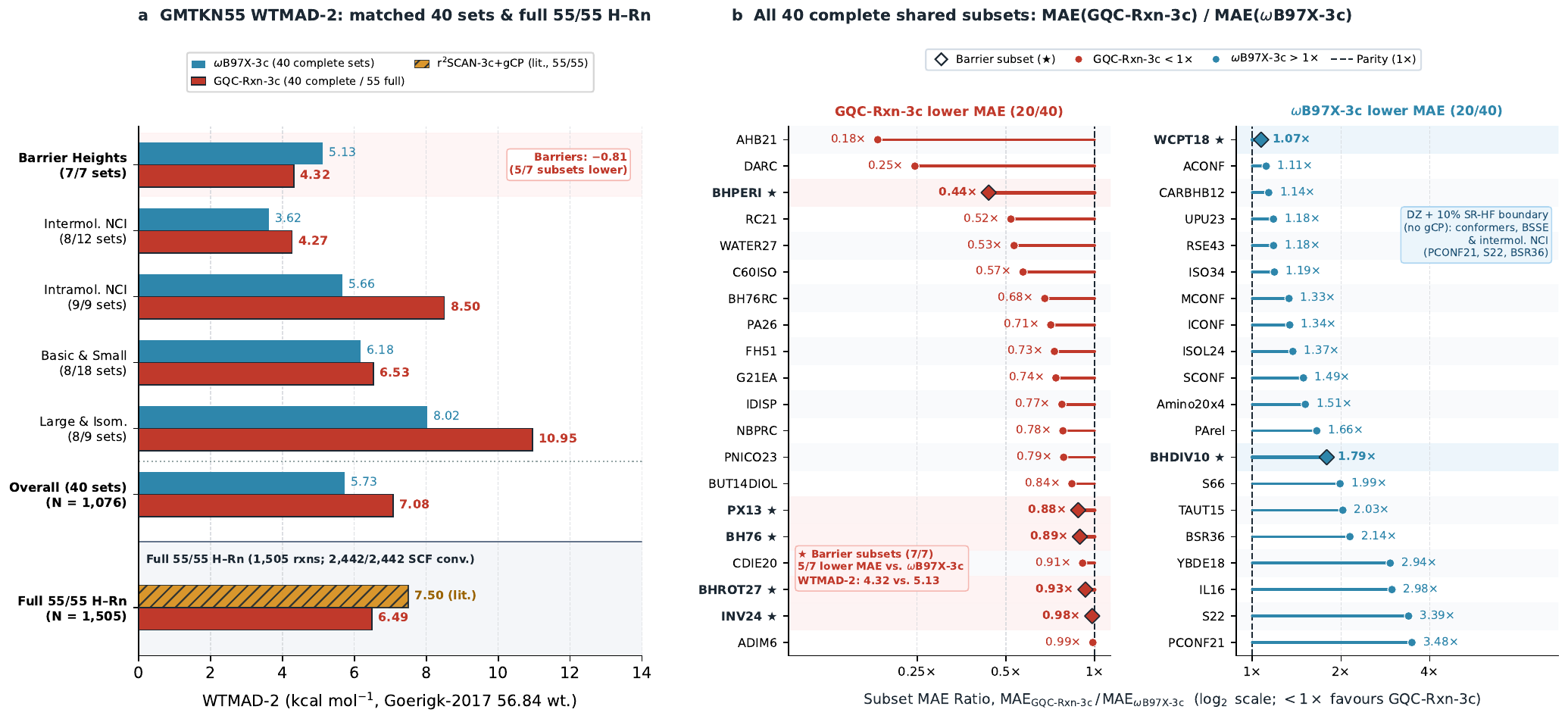}
\caption*{\textbf{Fig. 5 | GMTKN55 thermochemical transferability and matched-coverage comparison with $\omega$B97X-3c.} \textbf{a}, Category-level WTMAD-2 under the standard Goerigk-2017 56.84 weight (matching Table~3; 53/51/47-subset exclusion audits in Supplementary Table~S8a) across the 40 strictly matched complete subsets shared with $\omega$B97X-3c ($N = 1,076$ identical reactions including BH76RC): overall 7.08 versus 5.73, and barriers 4.32 versus 5.13. The separated bottom band shows full 55/55 GMTKN55 for GQC-Rxn-3c ($N = 1,505$, 2,442/2,442 converged): 6.49 versus published r$^2$SCAN-3c+gCP (7.50). \textbf{b}, Subset-level MAE ratios relative to $\omega$B97X-3c across all 40 matched complete shared subsets showing 20/40 lower MAEs (all 7 barrier subsets starred $\star$, 5/7 with lower MAE) alongside double-zeta BSSE and 10\% short-range exact-exchange boundaries.}
\end{figure}

\subsection{Zero-metal-training transition-metal catalysis and solvated Ni(III) stereoselectivity}

Evaluated without transition-metal training data across $3d$--$5d$ organometallic benchmarks (Table~3, Fig.~6a, and Supplementary Table~S11c), GQC-Rxn-3c converges 100\% of all 331 species across MOBH28, MOR41, and ROST61. On MOBH28 catalytic barriers ($n = 56$), it attains the lowest point-estimate MAE at 1.54~kcal~mol$^{-1}$ (max 4.76), tying triple-zeta $\omega$B97M-V/def2-TZVPD (1.65) and converged Skala-1.1/def2-TZVP (1.94 across 46/56 barriers) within bootstrap uncertainty while significantly outperforming M06-2X-D3(0), r$^2$SCAN-3c, $\omega$B97X-3c, metal-trained MACE-OMOL-0, and g-xTB ($p \le 0.006$). On closed-shell MOR41 ligand dissociations, MAE drops 67\% from v1.1 to 1.98~kcal~mol$^{-1}$ (max 5.10), matching $\omega$B97M-V/def2-TZVPD (1.95, $p = 0.93$) and significantly outperforming all six remaining baselines ($p \le 2.4 \times 10^{-4}$). On open-shell ROST61 reactions, MAE declines to 4.44~kcal~mol$^{-1}$---significantly ahead of M06-2X-D3(0) and g-xTB, indistinguishable in bootstrap MAE from MACE-OMOL-0 and $\omega$B97X-3c, and trailing r$^2$SCAN-3c (2.99, $p_{\mathrm{boot}} = 0.042$). Resolving the $Z_{\mathrm{eff}}$ artifact cuts ROST61 reaction~16 error nearly tenfold ($+44.17 \to +4.60$~kcal~mol$^{-1}$), leaving a single dicationic Rh(III/II) spin-crossover outlier (ROST61 reaction~57; Supplementary Table~S10).

Finally, we tested hundred-atom open-shell $d^7$ UKS convergence and fixed-geometry diastereomeric transition-state ordering ($\Delta\Delta E^\ddagger_{R-S}$) across all nine Ni(III) reductive-elimination catalysts (18 transition states, 78--132 atoms) curated by Gallarati, Doyle, and Sigman\cite{Gallarati_Nature_2026_v651_p637} from nine literature studies\cite{Cherney_JAmChemSoc_2014_v136_p14365,Poremba_JAmChemSoc_2017_v139_p5684,Cheng_NatCommun_2019_v10_p3549,Lau_JAmChemSoc_2021_v143_p15873,Cheng_ACSCatal_2021_v11_p11059,Huan_NatCommun_2021_v12_p3536,Hu_JAmChemSoc_2023_v145_p6270,Wang_NatCommun_2023_v14_p2322,Lan_JAmChemSoc_2024_v146_p25426} (Table~4, Fig.~6b,c, and Supplementary Table~S9). Because fixed-geometry gas-phase $\Delta\Delta E^\ddagger_{R-S}$ omits the solvation, conformer ensembles, and thermal free energies needed for experimental solution \%~e.e., we assess sign agreement against a designated gas-phase DFT reference: gas-phase r$^2$SCAN-3c on its eight converged pairs (including Lan et al.\cite{Lan_JAmChemSoc_2024_v146_p25426} at $-2.67$~kcal~mol$^{-1}$) and gas-phase H--Rn $\omega$B97X-3c on Cheng et al.\cite{Cheng_NatCommun_2019_v10_p3549} ($-2.97$~kcal~mol$^{-1}$). On Lan et al., gas-phase $\omega$B97X-3c converges to an alternate $+16.23$~kcal~mol$^{-1}$ minimum, giving 5/6 raw sign agreement across its six pairs overlapping r$^2$SCAN-3c while its 4/4 clean pairs match r$^2$SCAN-3c to 0.85~kcal~mol$^{-1}$. High global exact exchange (54\%) causes M06-2X-D3(0)/def2-TZVP to converge only 6/18 transition states (3/9 pairs) and invert the reference sign on the Cheng et al.\cite{Cheng_NatCommun_2019_v10_p3549} catalyst. Only GQC-Rxn-3c achieves complete 18/18 UKS convergence alongside 9/9 sign agreement with this designated gas-phase DFT reference (Table~4). Across the eight r$^2$SCAN-3c-converged pairs, it records 0.79~kcal~mol$^{-1}$ MAE (max 1.65)---versus 2.07 for MACE-OMOL-0 and 2.48 for g-xTB ($n=7$; small-sample exact tests in Methods)---and agrees with gas-phase $\omega$B97X-3c to 0.68~kcal~mol$^{-1}$ across the five clean overlapping pairs. Both MACE-OMOL-0 and g-xTB invert the designated gas-phase DFT reference sign on Cheng et al.\cite{Cheng_NatCommun_2019_v10_p3549} and the 132-atom Lan et al.\cite{Lan_JAmChemSoc_2024_v146_p25426} complex (reference-sensitivity breakdown in Table~4).

As an explicit self-consistent electronic-structure method, GQC-Rxn-3c also couples directly to the $N,N$-dimethylacetamide (DMA) continuum solvent model (C-PCM, $\varepsilon = 37.8$) used in the original study\cite{Gallarati_Nature_2026_v651_p637}, converging 18/18 open-shell transition states in solution (Table~4 and full all-nine-catalyst gas versus C-PCM values in Supplementary Table~S9). Across all nine pairs, continuum solvation preserves the gas-phase preference on 8/9 catalysts (median shift $|\Delta\Delta E_{\mathrm{solv}}| = 1.20$~kcal~mol$^{-1}$, including moderating Lau et al.\cite{Lau_JAmChemSoc_2021_v143_p15873} from $+3.50$ to $+0.99$~kcal~mol$^{-1}$), and reverses only the highly polar 131-atom Wang et al.\cite{Wang_NatCommun_2023_v14_p2322} complex ($+3.23 \to -2.80$~kcal~mol$^{-1}$, $\Delta_{\mathrm{solv}} = -6.03$~kcal~mol$^{-1}$). Independent r$^2$SCAN-3c+C-PCM cross-checks corroborate both largest solvation effects, moderating Lau et al.\ from $+3.41$ to $+1.81$~kcal~mol$^{-1}$ and reversing Wang et al.\ from $+3.18$ to $-1.51$~kcal~mol$^{-1}$---dielectric effects that are physically inaccessible to vacuum MLIPs such as MACE-OMOL-0.

\begin{table}[htbp]
\centering
\caption*{\textbf{Table 4 | Asymmetric catalysis test across nine 78--132-atom open-shell Ni(III) cross-coupling catalysts (18 UKS transition states; GQC-Rxn-3c shaded; bold marks best SCF/overall value per row).}}
\scriptsize
\renewcommand{\arraystretch}{1.22}
\setlength{\tabcolsep}{4.5pt}
\resizebox{\textwidth}{!}{%
\begin{tabular}{lccccc>{\columncolor{gqcbg}}c}
\toprule
Asymmetric Ni(III) Catalysis Metric & \shortstack{r$^2$SCAN-3c\\(+gCP Ref.)\textsuperscript{a}} & \shortstack{$\omega$B97X-3c\\(H--Rn)\textsuperscript{b}} & \shortstack{M06-2X-D3\\/TZVP} & g-xTB & \shortstack{MACE-\\OMOL-0} & \textbf{GQC-Rxn-3c} \\
\midrule
UKS SCF convergence (18 TSs, 78--132 atoms) & 17/18 (94.4\%) & 15/18 (83.3\%) & 6/18 (33.3\%) & 17/18 (94.4\%) & N/A (MLIP) & \textbf{18/18 (100.0\%)} \\
Complete SCF-converged / evaluated pairs (9) & 8/9 (88.9\%)\textsuperscript{a} & 7/9 (77.8\%)\textsuperscript{b} & 3/9 (33.3\%) & 8/9 (88.9\%)\textsuperscript{a} & 9/9 (MLIP, no SCF) & \textbf{9/9 (100.0\%)} \\
Designated gas-phase DFT sign agreement (all 9 / conv.)\textsuperscript{a} & 8/9 (8/8) & 6/9 (6/7) & 2/9 (2/3) & 5/9 (5/8) & 7/9 (7/9) & \textbf{9/9 (9/9)} \\
MAE / Max vs.\ r$^2$SCAN-3c+gCP (kcal~mol$^{-1}$; overlap $n$) & Ref. ($n=8$) & 6.59 / 18.90 ($n=6$)\textsuperscript{b} & 7.68 / 15.08 ($n=2$) & 2.48 / 4.78 ($n=7$) & 2.07 / 4.82 ($n=8$) & \textbf{0.79 / 1.65 ($n=8$)} \\
Self-consistent C-PCM (DMA, $\varepsilon=37.8$) UKS SCF (18 TSs) & ---\textsuperscript{c} & --- & --- & --- & N/A (vacuum) & \textbf{18/18 (100.0\%)} \\
\bottomrule
\end{tabular}%
}
\vspace{3pt}\begin{minipage}{\textwidth}\scriptsize \textsuperscript{a} Gas-phase reference uses official r$^2$SCAN-3c (+gCP) on all eight converged pairs (including Lan et al.\cite{Lan_JAmChemSoc_2024_v146_p25426} at $-$2.67~kcal~mol$^{-1}$) and gas-phase H--Rn $\omega$B97X-3c on Cheng et al.\cite{Cheng_NatCommun_2019_v10_p3549} ($-$2.97~kcal~mol$^{-1}$, where r$^2$SCAN-3c did not converge, NC; g-xTB is NC on Hu et al.\cite{Hu_JAmChemSoc_2023_v145_p6270}). Literature ORCA\cite{Neese_JChemPhys_2020_v152_p224108} $\omega$B97X-3c single points in Gallarati et al.\cite{Gallarati_Nature_2026_v651_p637} included continuum PCM solvation and are not used as gas-phase references here. Sign-count comparisons depend on reference selection: across the five pairs where both gas-phase DFT references converge and agree in sign, GQC-Rxn-3c and MACE-OMOL-0 both match 5/5. \textsuperscript{b} H--Rn $\omega$B97X-3c is NC or out of memory (OOM) on two pairs and converges to alternate local SCF minima on Cheng et al.\cite{Cheng_ACSCatal_2021_v11_p11059} and Lan et al.\cite{Lan_JAmChemSoc_2024_v146_p25426}; across clean overlapping pairs, GQC-Rxn-3c agrees to 0.68~kcal~mol$^{-1}$ ($n=5$) and $\omega$B97X-3c matches r$^2$SCAN-3c+gCP to 0.85~kcal~mol$^{-1}$ ($n=4$; Supplementary Table~S9). \textsuperscript{c} Full 18-TS C-PCM(DMA, $\varepsilon=37.8$) ran for GQC-Rxn-3c (18/18 converged); r$^2$SCAN-3c+C-PCM cross-checks (4/4 converged) confirm both Lau et al.\cite{Lau_JAmChemSoc_2021_v143_p15873} moderation ($+$3.41 to $+$1.81) and Wang et al.\cite{Wang_NatCommun_2023_v14_p2322} sign reversal ($+$3.18 to $-$1.51~kcal~mol$^{-1}$).\end{minipage}
\end{table}

\begin{figure}[htbp]
\centering
\includegraphics[width=\textwidth]{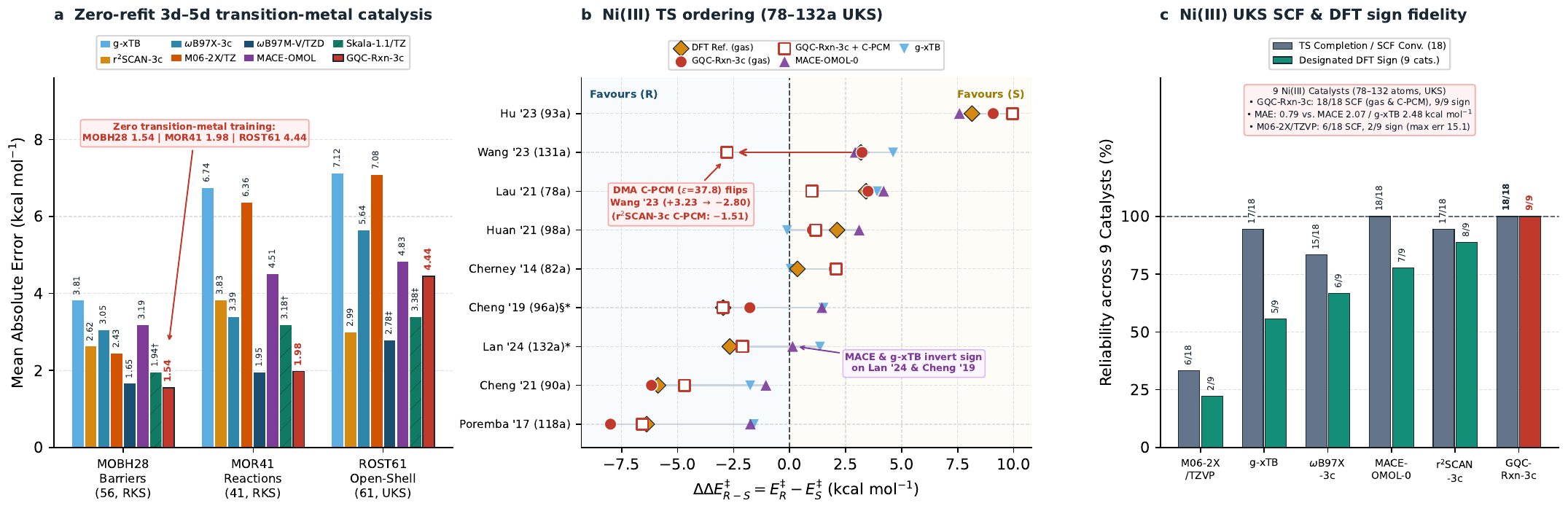}
\caption*{\textbf{Fig. 6 | Zero-metal-training organometallic catalysis and open-shell Ni(III) diastereomeric transition-state ordering.} \textbf{a}, MAE across $3d$--$5d$ transition-metal benchmarks (MOBH28, MOR41, ROST61; r$^2$SCAN-3c includes gCP). Daggers ($\dagger$) mark converged Skala-1.1/def2-TZVP subsets (46/56 MOBH28, 35/41 MOR41), and double daggers ($\ddagger$) mark published quadruple-zeta ROST61 values ($\omega$B97M-V/def2-QZVPP and Skala-1.1/def2-QZVP [59/61]; Table~3 symbol key). \textbf{b}, Fixed-geometry diastereomeric transition-state energy differences ($\Delta\Delta E^{\ddagger}_{R-S}$) across nine 78--132-atom Ni(III) catalysts\cite{Gallarati_Nature_2026_v651_p637}. Gas-phase GQC-Rxn-3c achieves 9/9 designated gas-phase DFT signs (MAE 0.79~kcal~mol$^{-1}$ across the eight r$^2$SCAN-3c+gCP pairs; $\S$ marks gas-phase $\omega$B97X-3c as reference on Cheng et al.\cite{Cheng_NatCommun_2019_v10_p3549}, while asterisks * mark catalysts where both MACE-OMOL-0 and g-xTB invert the designated DFT sign; g-xTB additionally inverts Huan et al.\cite{Huan_NatCommun_2021_v12_p3536}), and solvated GQC-Rxn-3c+C-PCM (DMA, $\varepsilon=37.8$) reverses Wang et al.\cite{Wang_NatCommun_2023_v14_p2322} from $+3.23$ to $-2.80$~kcal~mol$^{-1}$. \textbf{c}, Transition-state evaluation completion / UKS SCF convergence (MACE-OMOL-0 is a non-SCF MLIP) and designated gas-phase DFT sign agreement across methods.}
\end{figure}

\section{Discussion}

Moving density functional development beyond energy-only fitting and black-box parameter scaling shows that predictive accuracy need not come at the expense of physical interpretability\cite{Medvedev_Science_2017_v355_p49,Truhlar_NatComputSci_2026_v6_p222}. Operating within a physically constrained search space and reaction-family splits, our human--AI workflow produced a 16-parameter composite functional that competes across reaction barriers, coupled-cluster path forces, electron densities, vibrational smoothness, heavy-element geometries, and zero-metal-training $3d$--$5d$ transition-metal catalysis. Two features align this workflow with classical analytical method design rather than black-box curve fitting. First is physical parsimony: confronted with anionic barrier errors, heavy-bond contractions, and electron-count drift, the agent avoided higher polynomial degrees and empirical patches, instead identifying mathematical root causes and compressing the model twice ($20 \to 17 \to 16$ free parameters). Second is unified root-cause diagnosis: heavy-element contractions and organometallic dissociation outliers resolved together once core charge was removed from 1-SRB via $Z_{\mathrm{val}}$, and linear IP/EA offsets resolved alongside broad property gains upon enforcing $c_{\mathrm{os},00}=1$ and a neutral H-atom anchor without empirical IP/EA training data. Every term and every revision stays directly auditable to human electronic-structure intuition.

This case study also clarifies how human governance and automated agents complement each other in physical-science method development. Because electronic-structure theory lacks the exact proof-assistant oracle available in formal mathematics\cite{Tao_NoticesAmMathSoc_2025_v72}, automated functional search requires human physical guardrails. As recent studies of agent-guided functional search confirm\cite{Duston_arXiv_2026_p2605.05460,Chandrasekhar_arXiv_2026_p2611.13329}, unconstrained symbolic mutations easily overfit scalar energy benchmarks and fail outside their training distribution. Optimizing an isolated $E_{\mathrm{xc}}$ formula inside triple- or quadruple-zeta basis sets also yields incremental gains without overcoming their runtime cost, whereas co-designing $E_{\mathrm{xc}}$, diffuse double-zeta basis, 1-SRB, and ECP scaling as a single composite directly enables high-throughput reactivity. Auditing our complete development trace (five architectural branches across 480 deterministic Ridge grid points and 15 adjoint runs, using $\sim 85$~GPU-hours alongside CPU PySCF force and Hessian runs) illustrates a practical division of labour: automated agents accelerate kernel implementation, Hessian-whitened implicit adjoint optimization, and quantitative error decomposition across thousands of species, while human scientists supply asymptotic physical constraints, milestone problem framing (Table~1), and safeguards against benchmark overfitting. Without an equal-budget control comparing alternative human or automated workflows---and because the discovery trace itself relied on proprietary prerelease models---this study documents one collaborative trajectory rather than proving general autonomous discovery. Decoupling that stochastic trace from a deterministic, open-source 16-parameter functional---verified by exact limits, cross-engine and parameter-gradient checks, controlled force ablations, and post-freeze prospective barriers---provides a reproducible template for AI-assisted theory development.

Four physical boundaries of this single-reference 16-parameter composite remain transparent by construction, each pointing to a concrete analytical refinement. First, at the double-zeta Karlsruhe def2 level, omitting tight-$d$ polarization leaves modest residuals on hypervalent third-row bonds and trails triple-zeta baselines on Dip146 and relative Pol130 errors, while $4f$ lanthanides fall outside standard def2 ECP coverage and the $d^{10} \to p$-block $Z_{\mathrm{val}}$ reset ($12 \to 3$, e.g., Zn/Cd/Hg $\to$ Ga/In/Tl) remains untested on Group~11--12 bonds; lightweight tight-$d$ augmentation, lanthanide ECPs, and Group~11--12 validation define clear extensions. Second, omitting a dedicated non-local counterpoise term (gCP) leaves intramolecular BSSE on hydrocarbon bond-separation and conformer sets (such as BSR36 and PCONF21), suggesting a compact counterpoise complement to 1-SRB. Third, holding short-range exact exchange at 10\% (with $c_{\mathrm{ss},00}$ unconstrained) leaves self-interaction errors on odd-electron cations, fractional-charge ions, and concerted heterocyclic cycloreversions, alongside polar Si--O underbinding in triplet Brook rearrangements---pointing toward range-tuned or local-hybrid short-range exchange and polar main-group bonding as primary targets for future iterations. Fourth, strongly correlated spin-crossover complexes, diradicaloid transition states, and excited-triplet \texttt{minao} SCF traps lie outside standard single-reference initialization and call for automated broken-symmetry, closed-shell-promoted triplet guesses, and multireference diagnostics.

Finally, GQC-Rxn-3c points to practical complementarity between compact self-consistent electronic structure and machine-learning interatomic potentials. Building reactive foundation datasets on the scale of OMol25 consumes billions of CPU-hours of triple-zeta hybrid DFT\cite{Levine_arXiv_2025_p2505.08762}, yet MLIP-driven reaction discovery and asymmetric catalyst screening remain vulnerable to heavy-tailed barrier errors and gas-phase ordering inversions whenever trajectories enter unfamiliar transition-state regions. Combining coupled-cluster-supervised forces, $>99.9\%$ RKS/UKS convergence (only two failures across $>5{,}000$ evaluated species), 5.1--7.5$\times$ single-GPU speedups over triple-zeta $\omega$B97M-V and Skala-1.1 on the 45-atom test molecule, and native continuum solvation (ddCOSMO and C-PCM), GQC-Rxn-3c provides an affordable explicit-wavefunction oracle for high-throughput active-learning force generation and transition-state verification. More broadly, demonstrating that physically constrained agents can compress physical models rather than inflate them suggests a practical route for AI in the physical sciences: discovering compact, auditable theories that accelerate both quantum simulation and automated chemical discovery.

\section{Methods}

\textbf{Human--AI agent setup.} Functional discovery was performed in the Antigravity (\texttt{agy} v1.5.24--v1.5.28 across v1.0--v1.3; v1.5.29--v1.6.1 for post-freeze verification) agent environment powered by prerelease Gemini~4 Carbon (High) and Gemini~4 Neon (High) models (December 2026; both participated in initial architecture scoping, while parametrization, failure diagnosis, physical redesign, and periodic-table validation were carried out by Gemini~4 Neon). A human scientist supplied the open research goal, the five pre-Stage-I governance constraints defined in Results, and the brief milestone questions in Table~1. Across Stages~I--V, the agent explored five architectural branches (v1.0--v1.3 plus a rejected rational Pad\'e XC branch during Step~2 refinement, archived in Supplementary Note~2, that lowered SIE4x4 MAE from 18.04 to 12.48 but regressed BH9 validation barriers from 1.80 to 4.22~kcal~mol$^{-1}$), screening 480 deterministic Step-1 Ridge grid points over discrete $(\omega, c_{x,\mathrm{SR}}, a_1, a_2, \lambda)$ values and 15 self-consistent adjoint refinements (495 total evaluations). Total GPU compute was $\sim 85$ wall-clock GPU-hours ($\sim 12$~wall-clock GPU-hours [79.32 cumulative single-frame task-hours at $\sim 6\text{--}7\times$ same-GPU concurrency] for CC300 labeling, $\sim 8$~GPU-hours for GPU SCF screening/fitting support, and $\sim 65$~GPU-hours for external GPU baselines and verification), alongside CPU PySCF execution for force-supervised adjoint training, CC300 force evaluations, and 12-TS Hessians (Supplementary Note~2 and Table~S13).

\textbf{Mathematical formulation.} GQC-Rxn-3c uses the ma-def2-svp-pol orbital basis paired with def2-universal-jkfit\cite{Weigend_JComputChem_2008_v29_p167} and Karlsruhe def2-ECP ($Z \ge 37$): PySCF def2-SVP\cite{Weigend_PhysChemChemPhys_2005_v7_p3297} on H and Truhlar's minimally augmented ma-def2-SV(P)\cite{Zheng_TheorChemAcc_2011_v128_p295} (adding minimally augmented diffuse shells on supported $Z \ge 2$ elements while omitting the def2-SVP $f$-polarization shell on $d$-block transition metals) on $Z \ge 2$. This covers all 72 standard Karlsruhe def2 elements H--La ($Z = 1\text{--}57$) and Hf--Rn ($Z = 72\text{--}86$), while $4f$ lanthanides Ce--Lu ($Z = 58\text{--}71$) are explicitly rejected by the public PySCF/GPU4PySCF wrapper to prevent silent ECP omission. The total energy is
\begin{align}
E_{\mathrm{Rxn\text{-}3c}}[D_\alpha, D_\beta] &= E_{\mathrm{nuc}} + \mathrm{Tr}(D h) + \frac{1}{2}\mathrm{Tr}(D J[D]) + E_x^{\mathrm{HF,RSH}}(\omega, c_{x,\mathrm{SR}}, c_{x,\mathrm{LR}}) \nonumber\\
&\quad + E_{x,\mathrm{SR}}^{\mathrm{mGGA}}(\omega; \{c_{x,ij}\}) + E_c^{\mathrm{mGGA}}(\{c_{\mathrm{ss},ij}\}, \{c_{\mathrm{os},ij}\}) + E_{\mathrm{disp}}^{\mathrm{D4}} + E_{\mathrm{1\text{-}SRB}},
\end{align}
with exact physical constraints ($c_{x,\mathrm{LR}} = 1$, short-range exchange UEG $c_{x,00} = 9/10$, opposite-spin correlation UEG $c_{\mathrm{os},00} = 1$, DFT-D4 $s_6 = s_9 = 1$), four discrete Step-1 grid-screened hyperparameters locked to simple rationals ($\omega = 3/10\ \mathrm{bohr}^{-1}$, $c_{x,\mathrm{SR}} = 1/10$, $a_1 = 9/20$, $a_2 = 9/2$), fixed 1-SRB decay exponent $\eta = 9/2$, and inherited B97M coordinate scales ($\gamma_x = 0.004$, $\gamma_{\mathrm{ss}} = 0.2$, $\gamma_{\mathrm{os}} = 0.006$; alongside standard element-tabulated DFT-D4 atomic parameters and Pyykk\"o radii). The semilocal XC uses Gill--Toulouse short-range attenuation\cite{Gill_MolPhys_1996_v88_p1005,Toulouse_PhysRevA_2004_v70_p062505}, Stoll spin-resolved Perdew--Wang 1992 (PW92) local correlation\cite{Stoll_TheorChimActa_1978_v49_p143,Perdew_PhysRevB_1992_v45_p13244} (Libxc\cite{Lehtola_Softwarex_2018_v7_p1} \texttt{LDA\_C\_PW\_MOD}), and bounded B97M/$\omega$B97M coordinates ($u \in [0,1)$, $w \in [-1,1]$)\cite{Mardirossian_JChemPhys_2015_v142_p074111,Mardirossian_JChemPhys_2016_v144_p214110} truncated at $i+j \le 2$. Following the B97M/$\omega$B97M screening hierarchy, the $(i,j)=(1,1)$ cross term is retained in short-range exchange (5 fitted parameters alongside fixed $c_{x,00}=9/10$) and omitted from both correlation channels to avoid collinearity with $(1,0)$ and $(0,2)$, yielding 5 fitted same-spin terms ($c_{\mathrm{ss},00} = 57/839$ free) and 4 fitted opposite-spin terms (fixed $c_{\mathrm{os},00} = 1$) for 14 fitted semilocal parameters in total (full equations in Supplementary Note~1). Dispersion uses DFT-D4\cite{Caldeweyher_JChemPhys_2019_v150_p154122} ($s_6 = s_9 = 1$, fitted $s_8 = 217/771$), and 1-SRB uses Pyykk\"o single-bond covalent radii $R_{0,A}$\cite{Pyykko_ChemEurJ_2009_v15_p186} ($\eta = 9/2$, $s_1 = 5171/523000$):
\begin{equation}
E_{\mathrm{1\text{-}SRB}} = -s_1 \sum_{A < B} (Z_{\mathrm{val},A} Z_{\mathrm{val},B})^{1.0} \exp\!\left[-\eta \left(\frac{R_{AB}}{R_{0,A} + R_{0,B}}\right)^{3/2}\right],
\end{equation}
where $Z_{\mathrm{val},A}$ is the periodic-table valence electron count (tabulated alongside $R_{0,A}$ across all 72 supported def2 elements in Supplementary Table~S1b). All 16 fitted parameters are stored as exact rational fractions ($p/q$) to avoid decimal rounding drift across implementations (Supplementary Table~S1a).

\textbf{Datasets, benchmark governance, and overlap audits.} The main-group dataset comprises 2,997 species and 2,291 reactions spanning 10 trained main-group elements (H, B, C, N, O, F, Si, P, S, and Cl; prototype v1.0's 11-element scope also included Br, which did not appear in the filtered training reactions): BH9\cite{Prasad_JChemTheoryComput_2022_v18_p151} (405 train / 165 val / 777 out-of-sample, holding out 196/320 family IDs [61.3\%] spanning 259/449 reaction pairs [57.7\%], i.e., 518 barriers and 259 reaction energies), six GMTKN55 barrier subsets\cite{Goerigk_PhysChemChemPhys_2017_v19_p32184} (GMTKN55-6, 167 out-of-sample bond-breaking/forming barriers: BH76 [76], BHDIV10 [10], BHPERI [26], INV24 [24], PX13 [13], and WCPT18 [18]; the seventh GMTKN55 barrier subset, torsional-rotation BHROT27, enters the full 55/55 evaluation), W4-17\cite{Karton_JComputChem_2017_v38_p2063} (136 train / 58 val), S66x8\cite{Rezac_JChemTheoryComput_2011_v7_p2427} (368 train / 160 val), RSE43 (30 train / 13 val), and SIE4x4 (8 train / 4 val, excluding the 4 $\mathrm{He_2^+}$ points outside the 10 trained elements). Species were grouped by heuristic bond-change, local transition-state environment, and heavy-atom scaffold signatures and archived in the companion data repository. To document provenance unambiguously, non-training benchmarks fall into three tiers: (i) diagnostic-informed holdout sets whose aggregate errors motivated discrete Stage~III--V structural or exact-constraint revisions without ever entering continuous fitting (BH76, W4-17 third-row bonds, HMGB11, ROST61, and DIPCS10/G21IP/G21EA); (ii) non-training external benchmarks evaluated without refitting during v1.0--v1.3 development (held-out BH9, the remaining five GMTKN55-6 barrier subsets, CC300, Dip146, Pol130, CYCLO70, L7, MOBH28, MOR41, and the nine Ni(III) catalysts); and (iii) the post-freeze prospective blind suite of 160 previously untouched GSCDB137 barriers evaluated only after v1.3 was locked on 11 December 2026 (CRBH14, ORBH35, TMB11, and TRIP50-BH). Exhaustive rigid-body 3D-alignment audits across all 259 held-out BH9 reaction pairs confirm that excluding 10 regioisomeric reactant-formula pairs yields 1.84~kcal~mol$^{-1}$ across 498 barriers, and further removing every path sharing a forward reactant with training or validation splits within $10^{-4}$~\AA{} lowers MAE to 1.76~kcal~mol$^{-1}$ across 374 barriers (Supplementary Note~2).

GQC-Rxn-CC300 samples 300 C$_1$--C$_6$ (3--7 heavy atoms C/N/O) Transition1x paths\cite{Schreiner_SciData_2022_v9_p779} (1,500 frames: 1,085 train/val, 415 out-of-sample) evaluated with GenerativeQC\cite{Xu_arXiv_2026_p2611.24744} all-electron DF-CCSD(T)/CBS(D,T) energies and analytic forces via cc-pVDZ/cc-pVTZ two-point Helgaker extrapolation\cite{Helgaker_JChemPhys_1997_v106_p9639} ($\alpha_{\mathrm{HF}} = 1.63$, $\beta_{\mathrm{MP2}} = 3$, using matching cc-pVDZ-JKFIT/cc-pVTZ-JKFIT auxiliary sets for both HF and correlated integrals---a practical approximation relative to dedicated RI auxiliary sets and frozen-core correlated bases) plus a cc-pVDZ $\Delta[\mathrm{CCSD(T)}-\mathrm{MP2}]$ correction. Because Transition1x samples intermediate NEB sweeps, endpoint geometries retain residual forces ($> 0.01$~eV~\AA$^{-1}$), heuristic peak-energy TS frames exceed 1~eV~\AA$^{-1}$ on 10/83 held-out paths under Transition1x DFT forces (17/83 under DF-CCSD(T)/CBS), and another NEB image lies higher in reference energy on 6/83 paths. Structurally, a pre-TS or post-TS frame lies closer in RMSD to the opposite endpoint on 34/83 paths, 35/83 held-out paths (123/300 total under Pyykk\"o radii\cite{Pyykko_ChemEurJ_2009_v15_p186}) share identical reactant--product covalent adjacency, and all 79 validation paths have C$_4$ stoichiometry (Supplementary Note~2).

\textbf{Optimization and controlled force ablations.} Parameter optimization combines Step-1 fixed-density bounded Ridge screening with Step-2 directional-envelope implicit adjoint differentiation\cite{Kasim_PhysRevLett_2021_v127_p126403} (verified against direct parameter finite differences across RKS, UKS, and CC300 transition states in Supplementary Note~2). Using Hessian-whitened, bound-constrained L-BFGS-B, Step~2 jointly fits self-consistent reaction energies (208 training reactions $\le 10$ atoms spanning W4-17, S66x8, RSE43, and SIE4x4, with all 405 BH9 training reactions entering via the 947-reaction Step-1 fixed-density anchor), per-frame-averaged forces across 150 CC300 frames (30 complete five-frame paths) and 136 W4-17 training equilibrium molecules, and the basis-matched neutral H-atom energy penalty ($E(\mathrm{H}) = E_{\mathrm{UHF}}(\mathrm{H})$). In the matched-hyperparameter $2 \times 2$ force ablation (Supplementary Table~S2b), because each model whitens against its own active Hessian, energy-only Model~A's whitened upper edge on $s_1$ shifts slightly from 0.01447 to 0.01509; a dedicated energy-only control locked to Model~D's exact Cholesky transform and feasible box stops at the 25-iteration L-BFGS-B cap with 1.77~kcal~mol$^{-1}$ BH9 MAE and 4.09~$\mathrm{m}E_\mathrm{h}\,\mathrm{bohr}^{-1}$ atom-pooled CC300 forces, confirming a 39.6\% atom-pooled (39.1\% frame-averaged) force reduction. Regularization grids, loss weights, box bounds, and uniform baseline SCF settings (energy convergence threshold $10^{-9}/10^{-8}\ E_\mathrm{h}$, maximum 120/150 SCF cycles, level-shifted DIIS and second-order Newton fallbacks) are documented in Supplementary Note~2.

\textbf{Non-training validation and statistical testing.} All non-training benchmarks (Tier-1 diagnostic, Tier-2 external, Tier-3 post-freeze prospective, and W4-17 validation) were evaluated identically with frozen v1.3 parameters: W4-17 validation (58 molecules), HMGB11\cite{Grimme_JChemPhys_2015_v143_p054107} (11 Period~3--6 heavy bonds), Dip146\cite{Hait_JChemTheoryComput_2018_v14_p1969} (145 molecules), Pol130\cite{Hait_PhysChemChemPhys_2018_v20_p19800} (130 molecules; 129/130 fully converged, 295/296 components), complete 55/55 GMTKN55 (1,505 reactions including BH76RC; 51 strictly non-overlapping subsets and 40 complete shared subsets with $\omega$B97X-3c), CYCLO70\cite{Alfonso-Ramos_JChemTheoryComput_2025_v21_p8907}, L7\cite{Sedlak_JChemTheoryComput_2013_v9_p3364}, MOR41\cite{Dohm_JChemTheoryComput_2018_v14_p2596}, GSCDB137\cite{Liang_JChemTheoryComput_2025_v21_p12601} single-reference MOBH28\cite{Iron_JPhysChemA_2019_v123_p3761} (56 barriers), ROST61\cite{Maurer_JChemTheoryComput_2021_v17_p6134}, nine open-shell Ni(III) catalysts\cite{Gallarati_Nature_2026_v651_p637}, and the post-freeze prospective GSCDB137 barrier suite (160 barriers). Transition-state Hessian analyses use exact $3N-5$ linear and $3N-6$ nonlinear Eckart projection (Supplementary Tables~S7a--S7b). Paired bootstrap 95\% confidence intervals (100,000 resamples clustered by reaction pair, path, or molecule) and exact permutation tests are archived in Supplementary Table~S11c: on Pol130, cluster-bootstrap differences versus r$^2$SCAN-3c and M06-2X-D3(0) are non-significant ($p = 0.32$ and $0.14$) while per-molecule Wilcoxon tests favour the triple-zeta baselines (35/130 and 54/130 wins, $p = 2.4 \times 10^{-6}$ and $0.0019$); on TMB11 ($n = 11$), raw exact sign-flip tests versus $\omega$B97X-3c ($p = 0.019$) and MACE-OMOL-0 ($p = 0.037$) do not remain below 0.05 after five-way Holm correction; and on Ni(III), exact sign-flip tests versus MACE-OMOL-0 ($n = 8$, $p = 0.086$) and g-xTB ($n = 7$, $p = 0.063$) are borderline at small $n$.

\textbf{Prospective failure audits and auxiliary checks.} On CC300, closed-shell DF-RHF/cc-pVDZ stability audits detect external RHF$\to$UHF spin instabilities on 37/83 held-out TS frames (44.6\%, 115/415 overall), and DF-CCSD/cc-pVDZ yields elevated $T_1 / D_1$ values of $0.082 / 0.457$ on \texttt{sid4428} ($\mathrm{CH_4N_2O}$, 62.6\% perturbative $(T)$ share of the peak reference force) and $0.032 / 0.212$ on \texttt{sid9531} ($\mathrm{C_5H_8O_2}$). These two diradicaloid TS outliers account for 59.2\% of GQC-Rxn-3c's atom-pooled TS MSE; broken-symmetry UKS lowers their energies by 5.43 and 2.99~kcal~mol$^{-1}$, cuts their force RMSEs to 21.72 and 16.54~$\mathrm{m}E_\mathrm{h}\,\mathrm{bohr}^{-1}$, and lowers atom-pooled TS RMSE from 5.99 to 4.79~$\mathrm{m}E_\mathrm{h}\,\mathrm{bohr}^{-1}$ (excluding either outlier alone leaves GQC-Rxn-3c above MACE-OMOL-0, whereas excluding both reverses the pair; Supplementary Table~S11b). On TRIP50-BH, three forward barriers (reactions~24, 25, and 36) show shared $\ge 17$~kcal~mol$^{-1}$ deviations across GQC-Rxn-3c, $\omega$B97M-V, and M06-2X-D3(0). Post-hoc GPU multi-guess and closed-shell-promoted UKS audits across all 23 species of the seven flagged reactions (max \texttt{minao} parity $5\times 10^{-5}$~kcal~mol$^{-1}$) verify lower-energy ground triplets on six species ($-11.5$ to $-36.5$~kcal~mol$^{-1}$), cutting flagged SSE share from 81.0\% to 25.1\%, whereas triple-zeta basis and component decompositions on \texttt{TRIP50\_31}--\texttt{35} decompose the $+8.93$~kcal~mol$^{-1}$ reaction-energy bias into three additive terms: $+2.39$~kcal~mol$^{-1}$ double-zeta basis shift, $-0.95$~kcal~mol$^{-1}$ 1-SRB stabilization, and $+7.49$~kcal~mol$^{-1}$ intrinsic XC+D4 Si--O underbinding (archived manifests in Data availability and Supplementary Table~S10b). Additively decomposing the $+0.87$~kcal~mol$^{-1}$ default-protocol prospective gap versus $\omega$B97M-V assigns 47.9\% to CRBH14, 42.0\% to the 84 non-flagged TRIP50 barriers (2.17 versus 1.48--1.49 for $\omega$B97M-V/M06-2X-D3(0) and 2.55 for MACE-OMOL-0; including 18.4\% from the ten \texttt{TRIP50\_31}--\texttt{35} Brook barriers, which together with CRBH14 contribute 66.3\% of the gap from 15.2\% of barriers), and 5.8\% to the 14 flagged high-risk barriers. Additional checks verified full-coordinate transition-state optimizations, 72-element PySCF basis/ECP validation, and continuum solvation (ddCOSMO\cite{Cances_JChemPhys_2013_v139_p054111} and C-PCM; Supplementary Notes~3--9).

\textbf{GPU timing and cross-engine parity.} For single-GPU timing on the 45-atom BH9 test molecule, all six DFT methods were benchmarked inside the identical GPU4PySCF~1.9.3 / PySCF~2.14.0 environment (grid level~2, \texttt{conv\_tol} $= 10^{-9}\ E_\mathrm{h}$): frozen-v1.3 GQC-Rxn-3c with compiled CUDA/NVRTC XC (23.21~s; repeat 23.20~s) agrees with an uncompiled Python/NumPy XC routine (36.31~s) to sub-$\mu E_\mathrm{h}$ and sub-$10^{-4}\ \mathrm{m}E_\mathrm{h}\,\mathrm{bohr}^{-1}$ precision, and archived GenerativeQC native CUDA runs on the identical functional form and basis (v1.1 constants) complete in 21.2--22.4~s and scale smoothly to a 101-atom alkane ($\mathrm{C_{33}H_{68}}$, grid~3) within 6.4~GB of GPU memory (Supplementary Table~S12). Cross-engine parity checks across 6/6 test molecules confirm energy agreement to $0.0\ \mu E_\mathrm{h}$ on CPU, $\le 0.0002\ \mu E_\mathrm{h}$ on GPU4PySCF Python-XC, and $\le 0.0112\ \mu E_\mathrm{h}$ with compiled CUDA-XC. CPU analytic force RMSD is $\le 0.00020$ and finite-difference (FD) error is $\le 0.00022\ \mathrm{m}E_\mathrm{h}\,\mathrm{bohr}^{-1}$, while compiled CUDA-XC GPU4PySCF force parity is $\le 0.00056\ \mathrm{m}E_\mathrm{h}\,\mathrm{bohr}^{-1}$ against CPU analytic forces ($\le 0.00089\ \mathrm{m}E_\mathrm{h}\,\mathrm{bohr}^{-1}$ for direct GPU analytic versus GPU FD; Supplementary Table~S13). The public PySCF/GPU4PySCF wrapper supports CPU analytic forces and GPU SCF energies while explicitly guarding against unpatched GPU4PySCF grid-response force calls that discard custom XC hooks; reproducing the 23.21~s GPU analytic-force timing and $\le 0.00056\ \mathrm{m}E_\mathrm{h}\,\mathrm{bohr}^{-1}$ force parity uses the standalone CUDA/NVRTC GPU force-benchmark scripts or native GenerativeQC CUDA (Code availability).

\textbf{Software and computational environment.} Electronic-structure training, force evaluations, and Hessian calculations ran with PySCF\cite{Sun_JChemPhys_2020_v153_p24109} (v2.14.0), Libxc\cite{Lehtola_Softwarex_2018_v7_p1} (\texttt{LDA\_C\_PW\_MOD}), DFT-D4\cite{Caldeweyher_JChemPhys_2019_v150_p154122}, geomeTRIC\cite{Wang_JChemPhys_2016_v144_p214108} (v1.1.1), and SciPy\cite{Virtanen_NatMethods_2020_v17_p261} (v1.18.1, L-BFGS-B). Single-GPU timings, continuum C-PCM solvation, and GPU DFT evaluations used GPU4PySCF\cite{Wu_WiresComputMolSci_2025_v15_pe70008} (v1.8.1 and v1.9.3) and GenerativeQC\cite{Xu_arXiv_2026_p2611.24744} on NVIDIA GeForce RTX~5090 GPUs. External baselines used the published g-xTB\cite{Froitzheim_ChemRxiv_2025}, MACE-OMOL-0\cite{Levine_arXiv_2025_p2505.08762} (\texttt{extra\_large}, FP64 across all benchmarks), AIMNet2-rxn\cite{Anstine_SciAdv_2026_v12_peaea1557}, and Skala-1.1\cite{Luise_arXiv_2026_p2506.14665} packages.

\section*{Data availability}
All frozen benchmark splits (\texttt{datasets/\allowbreak frozen/\allowbreak benchmark\_\allowbreak bundle\_\allowbreak 2026-12-04-v1.json}), the complete 1,500-frame GQC-Rxn-CC300 DF-CCSD(T)/CBS(D,T) reaction-path geometries and energy/force labels (\texttt{datasets/\allowbreak frozen/\allowbreak cc300\_*.json}), the discovery decision record (\texttt{manifests/\allowbreak pub/\allowbreak autonomous\_\allowbreak discovery\_\allowbreak ledger.json}), and all archived benchmark and audit manifests (\texttt{manifests/}) supporting Tables~1--4, Figs.~1--6, and Supplementary Tables~S1a--S13 are hosted in the \texttt{gqc-rxn-3c} repository (\url{https://github.com/jinzhezenggroup/gqc-rxn-3c}; archival Zenodo DOI to be minted upon publication).

\section*{Code availability}
The complete GQC-Rxn-3c fitting, benchmarking, and evaluation code, including the public PySCF/GPU4PySCF calculator wrapper (\texttt{src/\allowbreak gqc\_rxn/\allowbreak pyscf\_plugin.py}), the standalone GPU4PySCF CUDA/NVRTC force-parity and unified timing scripts (\texttt{scripts/\allowbreak benchmark\_\allowbreak gpu4pyscf\_\allowbreak v13\_\allowbreak forces.py} and \texttt{scripts/\allowbreak benchmark\_\allowbreak gpu4pyscf\_\allowbreak 193\_\allowbreak all\_\allowbreak baselines.py}), unit tests, and figure scripts, is available at \url{https://github.com/jinzhezenggroup/gqc-rxn-3c} (MIT License). Native CUDA electronic-structure kernels are implemented in GenerativeQC\cite{Xu_arXiv_2026_p2611.24744} (\url{https://github.com/njzjz/GenerativeQC}).

\section*{Acknowledgements}
J.Z.\ was supported by the National Natural Science Foundation of China (Grant No.~22603140), the Advanced Materials National Science and Technology Major Project (No.~2025ZD0618702), and the Fundamental Research Funds for the Central Universities. T.Z.\ was supported by the National Natural Science Foundation of China (Grant Nos.~92461313 and 22361132538), the AI for Science Program of the Shanghai Municipal Commission of Economy and Informatization (Grant No.~2025-\allowbreak GZL-\allowbreak RGZN-\allowbreak BTBX-\allowbreak 01004), and the Open Research Fund of Suzhou Laboratory (No.~SZLAB-\allowbreak 1508-\allowbreak 2024-\allowbreak TS017). The AI-driven experiments, simulations, and model training were performed on the robotic AI-Scientist platform of the Chinese Academy of Sciences. The numerical calculations were performed on the supercomputing system in the Supercomputing Center of the University of Science and Technology of China. The authors acknowledge ChatGPT and Gemini for assistance with software development and manuscript preparation.

\section*{Competing interests}
The authors declare no competing interests.

\section*{Supplementary Information}
Supplementary Note~1 and Tables~S1a--S1b provide full mathematical definitions, exact rational parameters, and the 72-element supported def2 $(Z_{\mathrm{val}}, R_{0,A})$ table (with $4f$ lanthanide Ce--Lu exclusion explicitly marked). Notes~2--5 and Tables~S2--S7b document the discovery protocol, search and compute budget, controlled force ablations, Dip146/Pol130 density benchmarks, W4-17 and HMGB11 geometries, exact linear/nonlinear 12-TS Hessians, grid smoothness, saddle-point optimizations, and ddCOSMO solvation checks. Notes~6--9 and Tables~S8a--S13 present the complete 55-subset GMTKN55 breakdown, strictly matched 40-subset harmonization and subset-exclusion audits, per-catalyst Ni(III) designated gas-phase DFT reference tables, ROST61 decomposition, post-freeze prospective GSCDB barriers, additional baselines, unified CC300 force aggregation, paired cluster-bootstrap CIs, RTX~5090 timing breakdowns, CPU/GPU PySCF parity checks, and the public guarded PySCF/GPU4PySCF calculator wrapper.

\bibliographystyle{unsrtnat}
\bibliography{combined}
\end{document}